%% file: main_r2.tex
\documentclass[lettersize,journal]{IEEEtran}
\input{preamble}

\title{Large, Protruding 3D Image Presentation Using Multiple Non-Aligned Monitors With Perceptual Transparency Yielding Mixed Reality Presence}

\author{Yuri Mikawa%
\thanks{The University of Tokyo, JST PRESTO}
 and Taiki Fukiage%
\thanks{Communication Science Laboratories, NTT, Inc.}
\thanks{Manuscript received October 1, 2025; revised July 3, 2026.}}

\IEEEpubid{0000--0000/00\$00.00~\copyright~2021 IEEE}

\begin{document}
\maketitle

\input{main_r2_body}

\bibliographystyle{IEEEtran}
\bibliography{template}

\vspace{11pt}

\begin{IEEEbiography}[{\includegraphics[width=1in,height=1.25in,clip,keepaspectratio]{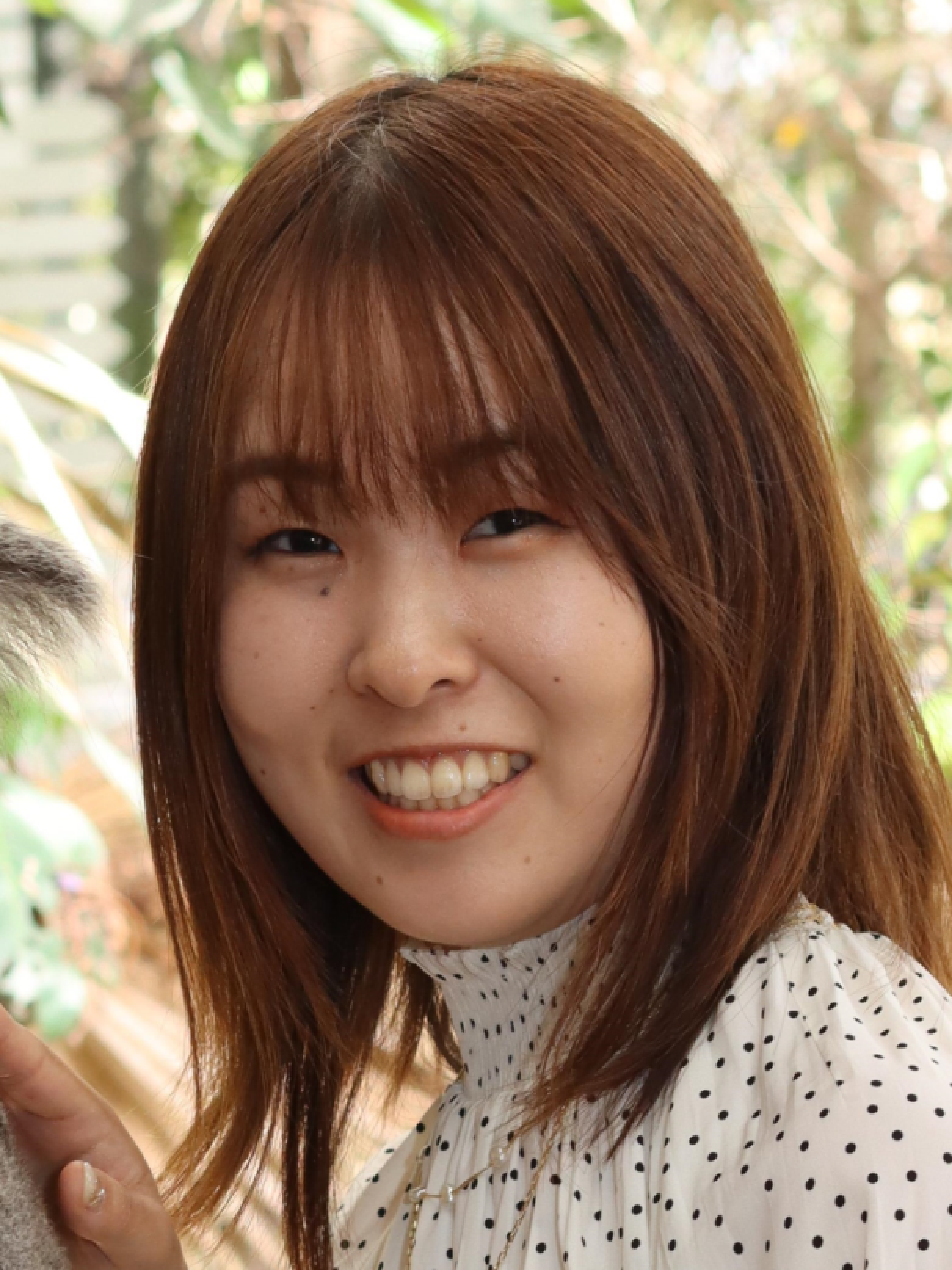}}]{Yuri Mikawa} received the BE, ME, and PhD degrees in information science and technology from the University of Tokyo, Japan, in 2018, 2020, and 2023, respectively. She was a guest doctorate at the Technical University of Munich, Germany, until 2023. She is currently an assistant professor at the University of Tokyo, Japan, and a JST PRESTO researcher, Japan. Her research interests include virtual/augmented reality display of aerial images and projection mapping with high-speed vision and visual perception.
\end{IEEEbiography}

\vspace{11pt}
\begin{IEEEbiography}[{\includegraphics[width=1in,height=1.25in,clip,keepaspectratio]{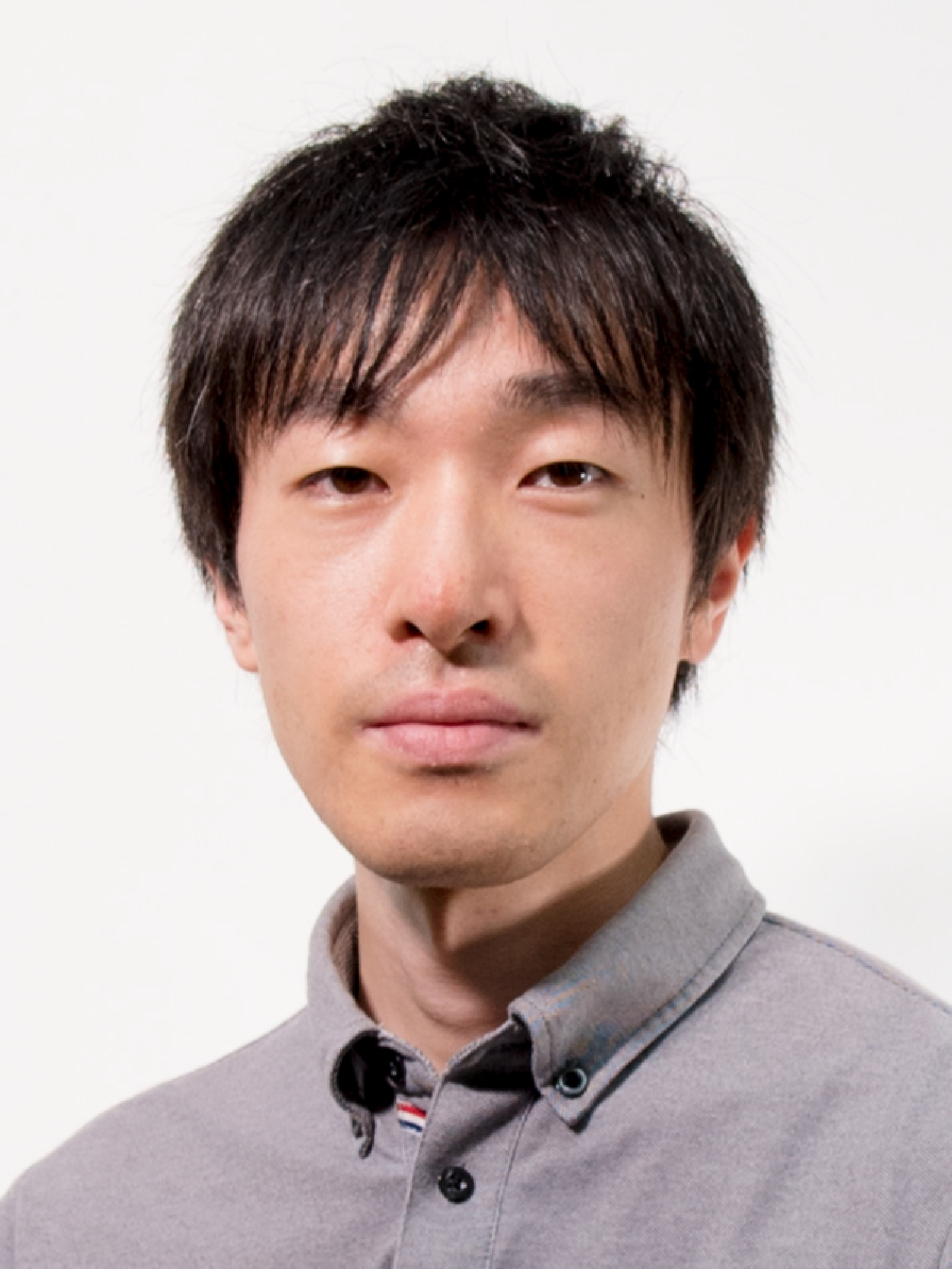}}]{Taiki Fukiage}
is a Senior Researcher in the Sensory Representation Group at the Human Information Science Laboratory, Communication Science Laboratories, NTT, Inc. He received his Ph.D. in Interdisciplinary Information Studies from the University of Tokyo in 2015. Since joining Communication Science Laboratories, NTT, Inc. in 2015, he has been studying media technologies grounded in scientific knowledge of visual perception. He is a member of the Vision Sciences Society and the Vision Society of Japan.
\end{IEEEbiography}

\vfill

\end{document}

%% file: preamble.tex
\usepackage{amsmath,amsfonts}
\usepackage{algorithmic}
\usepackage{algorithm}
\usepackage{array}
\usepackage[caption=false,font=normalsize,labelfont=sf,textfont=sf]{subfig}
\usepackage{textcomp}
\usepackage{stfloats}
\usepackage{url}
\usepackage{float}
\usepackage{multirow}
\usepackage{verbatim}
\usepackage{graphicx}
\usepackage{cite}
\newcommand{\mcl}[1]{\multicolumn{1}{l}{#1}}
\newcommand{\psss}[1]{\mcl{\textbf{$<$#1**}}}
\newcommand{\pss}[1]{\mcl{\textbf{#1*}}}
\newcommand{\ps}[1]{\mcl{\textbf{#1$^\dagger$}}}

\usepackage{xurl}
\usepackage[hidelinks]{hyperref}

\usepackage{bm}
\usepackage{color}
\usepackage{amssymb}
\usepackage{indentfirst}
\usepackage{enumitem}
\usepackage{booktabs}

%% file: main_r2_body.tex
\begin{abstract}
Conventionally, to present large three-dimensional (3D) images from multiple monitors, the monitors of the same type have been aligned, and it has been believed that 3D images are presented only behind the monitors, as the bezels obstruct the images. We propose BrickDisplay, a display presenting 3D images from multiple non-aligned monitors of the different types. Despite this arrangement, the target 3D image is perceived to protrude from the monitors by inducing perceptual transparency (PT). 
A user study on the BrickDisplay system evaluated the protrusion and completion effects of the 3D images. Our results provide practical design guidelines, demonstrating that the luminance relationship between the monitor background and the physical gaps is key to success, and that complex image intensity adjustments---specifically designed to strictly satisfy the PT conditions---are often unnecessary in practical use cases. 
Furthermore, a subjective experiment demonstrated that BrickDisplay can evoke a strong sense of mixed reality (MR) object presence under favorable conditions, indicating the possibility where the general public can enjoy a floating 3D image in the real world only with lightweight 3D glasses.
\end{abstract}


\section{Introduction}

\begin{figure*}
    \centering
    \includegraphics[width=\linewidth]{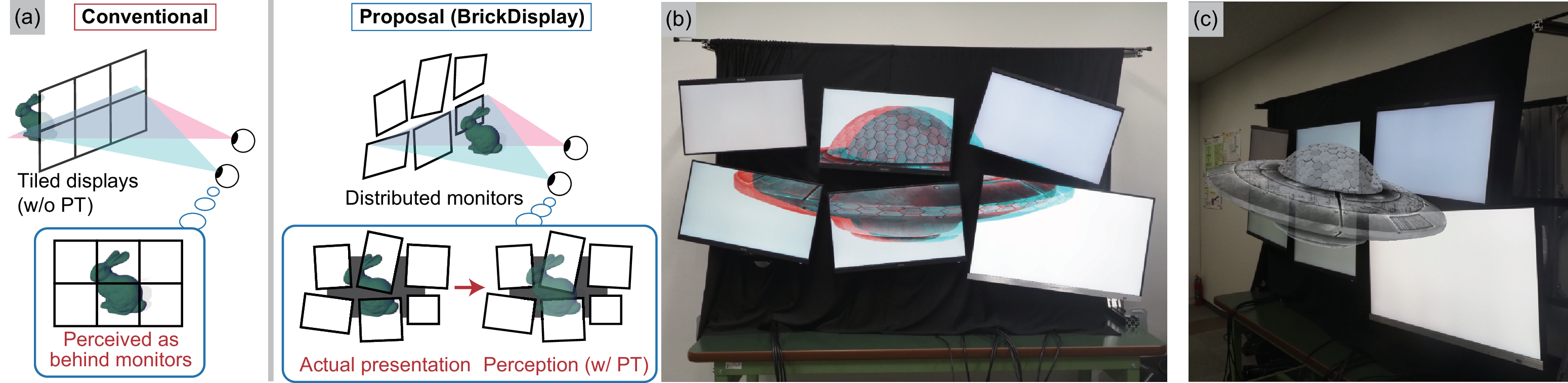}
    \caption{(a) Comparison of methods for presenting 3D images using multiple monitors. (Left) Conventional methods aligned homogeneous monitors to present 3D images. The physical bezels provide occlusion cues that conflict with stereoscopic disparity, placing a constraint on the depth of the 3D images. (Right) A proposed display, BrickDisplay, allows irregular arrangements of heterogeneous monitors. Despite this arrangement, 3D images are perceived to be translucent and to protrude from monitors, beyond both frame and gap obstruction, by introducing perceptual transparency (PT). (b) The appearance of a large protruding 3D image of a UFO displayed by BrickDisplay using anaglyph. (c) Conceptual illustration of how the UFO appears to protrude from BrickDisplay when observed via anaglyph 3D glasses. This schematic is intended to illustrate the protrusion effect rather than the exact visibility from this viewpoint.}
    \label{fig:teaser}
\end{figure*}

\IEEEPARstart{I}{n} virtual and augmented reality (VR/AR), it is desirable to present large 3D images with affordable lightweight glasses or with the naked eye. 
Conventionally, large screens with polarized glasses like those in cinemas are mostly used \cite{cinema3d,140-inch-parallax,kawakita20123d}, but are limited to dark rooms due to projection and require a special large room for installation and storage. A large monitor has a high luminance but is expensive and vulnerable in the case of malfunction, along with difficulty in installation and storage.
As a solution to them, multiple monitors have been aligned to present large 3D images, called tiled displays \cite{sandin2005varriertm,ponto2015dscvr,takaki2014tiled,sommer2019tiled} (Fig. \ref{fig:teaser}(a) left), providing affordable solutions to present large 3D images. However, preparing multiple homogeneous monitors and aligning them perfectly was still labor-intensive. 

There was also another problem with tiled displays when a stereoscopic 3D object was intended to protrude across monitor boundaries. As shown in Fig. \ref{fig:teaser}(a) left, the bezels of the monitors can act as occlusion cues that conflict with the binocular disparity cue for protrusion, making the image appear clipped by, or located behind, the monitor frames. Thus, there was a constraint on the depth of the 3D images, restricting the range of image expressions. 

In this study, we propose a novel display called BrickDisplay, where monitors of different types and sizes are arranged irregularly, allowing gaps between them (Fig. \ref{fig:teaser}(a) right, (b)). Nonetheless, 3D images are perceived to protrude from the entire monitor array (Fig. \ref{fig:teaser}(c)). This is achieved by leveraging perceptual transparency (PT), a visual illusion that makes the 3D images appear to float translucently in front of the display \cite{metelli1974perception}. When PT is induced, modal completion occurs simultaneously, causing viewers to perceive the contours of the image as continuous across the gaps \cite{Varin1971}.

Inducing PT on such an irregularly arranged display requires two key conditions. First, the contours of the 3D image must be perceived as consistent across the gaps. To achieve this, this paper presents the methods for building BrickDisplay, which involve both the posture calibration of multiple monitors and the consistent rendering of binocular parallax across them. Second, specific lightness conditions must be met. As illustrated in the example of stereoscopic PT (top of Fig. \ref{fig:transparency-explanation}(a)), the target is perceived to be in front of the gap, when its lightness is between that of the gap and the background. This perception is further enhanced by stereopsis \cite{anderson2003}. 

We evaluated the induction of PT by assessing the perception of protrusion and completion effects of 3D images presented on BrickDisplay in comparison with an ordinary large 3D display, with varying conditions of image luminances, target 3D images, gap texture, monitors alignment, and animations. The results were used to identify the conditions necessary for the general public to enjoy protruding 3D images.

Furthermore, the sense of object presence in mixed reality (MR) was evaluated in BrickDisplay, as the preceding assessment of protrusion and completion effects alone was insufficient to determine whether observers cognitively perceived the 3D image as a floating object in real space. For reference, the Microsoft HoloLens 2 \cite{hololens2} was used as a benchmark device, and the mixed reality experience questionnaire (MREQ) \cite{MREQ} was employed to assess object presence. The results confirmed that high object presence occurred under conditions that enhanced protrusion and completion effects, indicating that BrickDisplay can deliver a floating 3D image experience to the general public using only lightweight anaglyph 3D glasses.

Our BrickDisplay, a novel display made of non-aligned heterogeneous monitors, is attractive in its easy installation compared to conventional tiled displays; there is no need to perfectly align the monitors and remove bezels. 
It is now easier than ever to replace the broken monitor by bringing different types of monitors. BrickDisplay has a variety of applications for presenting large, protruding 3D images; the life-size presentation of 3D humans/animals is useful for sports/dance training, culture learning, and remote communication.

The contributions of this research are as follows:
\begin{itemize}
    \item \textbf{System Integration} – We developed a complete pipeline for positional calibration, color-gamut matching, and 3D anaglyph rendering across multiple heterogeneous monitors.


\item \textbf{User-Study on Image Effects} – We systematically evaluated protrusion and completion effects under varied target stimuli, scaling methods, gap textures, monitor alignments, and animation, producing practical guidelines for high-quality protruding 3D imagery.

\item \textbf{Mixed Reality (MR) Presence Validation} – We evaluated MR object presence relative to the HoloLens 2 benchmark, showing that BrickDisplay can evoke a strong sense of MR object presence using only lightweight 3D glasses, particularly under favorable conditions that facilitate PT (e.g., thicker targets, protruding disparity, and narrower gaps).

\item \textbf{Demonstrated Applications} – We showcased flexible layouts for life-size content, quick hardware replacement, and sports visualization scenarios.

\end{itemize}

While the system architecture itself builds on established multi-monitor calibration and rendering methods, this paper's central contribution is the design and validation of a practical system that leverages perceptual effects to visually bridge monitor boundaries, making large-scale 3D imagery more accessible and user-friendly.

The remainder of this paper is structured as follows. Section~\ref{sec:related-works} reviews related work. 
Sections~\ref{sec:system} and \ref{sec:eval-pos} describe the system implementation of BrickDisplay. Sections~\ref{sec:eval-PT} and~\ref{sec:Presence} present user studies evaluating the protrusion/completion effects and MR object presence, respectively. Finally, we showcase applications in Section~\ref{sec:demo}, discuss limitations in Section~\ref{sec:discussion}, and conclude in Section~\ref{sec:conclusion}.

\section{Related works}\label{sec:related-works}

\subsection{Perceptual transparency and modal completion}\label{sec:ref-transparency}

\begin{figure}
    \centering
    \includegraphics[width=\linewidth]{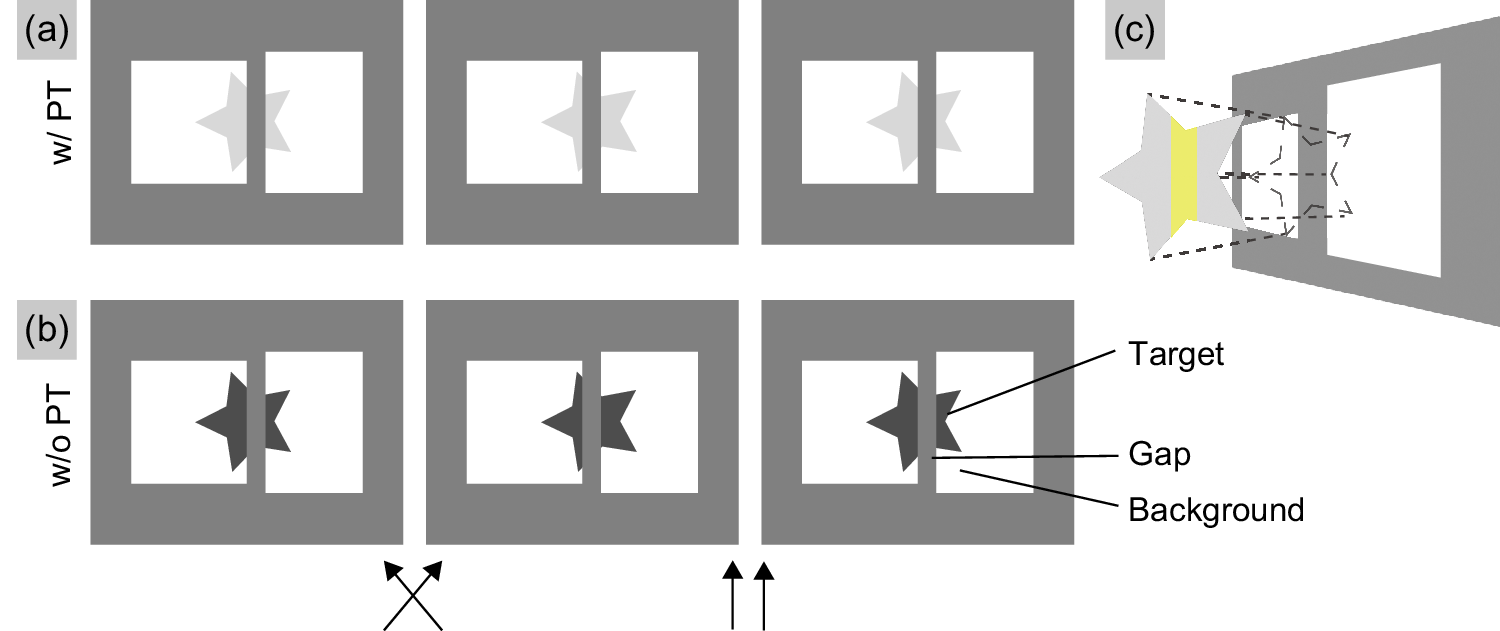}
    \caption{Stereoscopic perceptual transparency (PT) illustration. The 1st–2nd columns depict cross-viewing, and the 2nd–3rd columns depict parallel viewing.
(a) When PT is established—i.e., the target lightness lies between the gap and background lightness—the target star appears in front of the gap in stereoscopic viewing, despite the pictorial depth suggesting the opposite.
(b) When PT is not established, the target star is perceived as recessed within the gap even with stereoscopy.
(c) When PT is established like (a), the target star is perceived as protruding over the gap in stereoscopy. The missing part of the target is visually interpolated (shown in translucent yellow), giving the impression of a translucent object extending across the gap.}
    \label{fig:transparency-explanation}
\end{figure}

Perceptual transparency (PT) refers to the phenomenon in which a single physical surface is perceived as two overlaid layers—one in front and one behind—based on lightness relationships and spatial configuration \cite{metelli1974perception}. While PT is often observed at X-junctions where contours of different surfaces intersect, it can also be induced without such junctions. The condition for PT to occur in this configuration has been described as the target's lightness falling between that of the gap and the background \cite{photopic-phantom}. When this condition is met, the fragmented surfaces are perceived as a single, coherent, translucent figure layered in front of the gap (Fig. \ref{fig:transparency-explanation}(a)). Conversely, if the lightness relationship is not satisfied, the target is perceived as recessed into the gap (Fig. \ref{fig:transparency-explanation}(b)). Binocular disparity is known to strengthen this PT effect \cite{anderson2003}, as the depth cue reinforces the perception of a translucent layer in front of the gap. PT has been extensively investigated in contexts such as gratings \cite{dark-phantom,light-phantom}, lightness constraints \cite{anderson2003,x-junction}, and occluder width \cite{phantom-width,kitaoka2001similarity}. 
Recent research has examined perceptual transparency in more naturalistic scenes \cite{kimura2023two,Falkenberg2024TransparentLayerConstancy,Kim2026DynamicTransparency}. However, these studies have primarily focused on basic perceptual mechanisms, and how such perceptual principles can be leveraged in application-oriented display systems remains underexplored.


When PT occurs, the contour of the occluded portions of the star is perceived as continuous within the gap, despite being physically absent. This phenomenon is known as modal completion, in which the visual system infers and fills in missing information to produce a coherent percept \cite{Varin1971,bressan1997neon}, as illustrated by the translucent yellow area in Fig. \ref{fig:transparency-explanation}(c). 
Beyond the perceptual completion of local contours, higher-level cognitive processes are essential for integrating the fragmented visual information across the gaps into the percept of a single object. Biederman’s Recognition-by-Components theory proposes that objects are represented as an arrangement of basic 3D shapes (geons), allowing the whole object to be recognized from its visible components even under missing information \cite{biederman1987RBC}. BrickDisplay is designed on the premise that the human brain leverages this powerful cognitive completion ability to fill in the physically missing information in the gaps between monitors, thereby perceiving a single, coherent 3D object.

\subsection{Displays Leveraging Perceptual Transparency}
Researchers have explored leveraging perceptual transparency (PT) to overcome fundamental limitations in display systems. For instance, in Mixed Reality (MR), Fukiage et al. resolved contradictory occlusions by adjusting intensity at object boundaries to create a transparency illusion suggesting the correct depth order~\cite{fukiage2012ismar}. Ando et al. utilized PT in their multi-slit stereoscopic display~\cite{ando2014slit,ando2016slit}. Their system was initially limited to producing 3D images behind the device's physical slits. They overcame this restriction with an approach conceptually similar to our own, exploiting a transparency illusion to make the images appear to float in front of the slits. While these prior applications demonstrate the power of PT, they have been tailored to specific contexts like occlusion rendering or displays with regularly structured apertures.

\subsection{Large 3D aerial display}

Various approaches for presenting large aerial images have been proposed, each with distinct advantages and limitations \cite{urey2011state,koulieris2019near}. Large displays exceeding 100 inches, whether used with 3D glasses in cinemas \cite{shaw1983imax,cj4dplex} or autostereoscopic techniques such as parallax barriers and lenticular lenses \cite{140-inch-parallax,cinema3d,kawakita20123d}, face significant challenges in manufacturing and storage due to their size. Arc-3D displays \cite{suyama-arc3d-2015} offer low cost and easy storage, similar to our approach, but require pre-engraved lines and can only present static imagery.
To address these scalability issues, tiled displays \cite{li2000building,renambot2004sage,ponto2010giga,yamaoka2011visualization} have been used to create large 2D images by aligning homogeneous monitor arrays, and some have extended these to 3D \cite{sandin2005varriertm,ponto2015dscvr,takaki2014tiled,sommer2019tiled}. Nonetheless, prior work assumed bezels restricted 3D presentation to behind the monitors \cite{liao2005scalable,okaichi2017integral}. Furthermore, this approach requires additional effort to purchase and prepare monitors of the same type and to align them. It may also be difficult to install the display when it interferes with existing wall-mounted facilities, such as switches. In contrast, BrickDisplay intentionally allows irregular monitor placement and gaps, yet—by exploiting PT—still enables the perception of 3D images protruding over bezels and gaps. This design enables large-screen presentations using existing heterogeneous monitors and relaxes installation constraints caused by wall-mounted facilities.

Other approaches for large aerial displays include drone-based systems. However, multi-drone displays \cite{disney-research-drone-show} require substantial safety and operational management, including collision-aware path planning \cite{vanDenBerg2011reciprocal}, restricted flight areas, geofencing, emergency landing procedures, weather monitoring, and regulatory approval \cite{faaOperationsOverPeople}. As a result, research demonstrations are typically conducted in controlled environments or simulations, and public deployment is generally limited to distant viewing rather than close-range presentation.
A single-drone approach that avoids contact hazards \cite{yamada2019zerone} exists, but no scalable method has yet been developed for enlarging the display area by increasing the number of drones.

\begin{figure*}
    \centering
    \includegraphics[width=\linewidth]{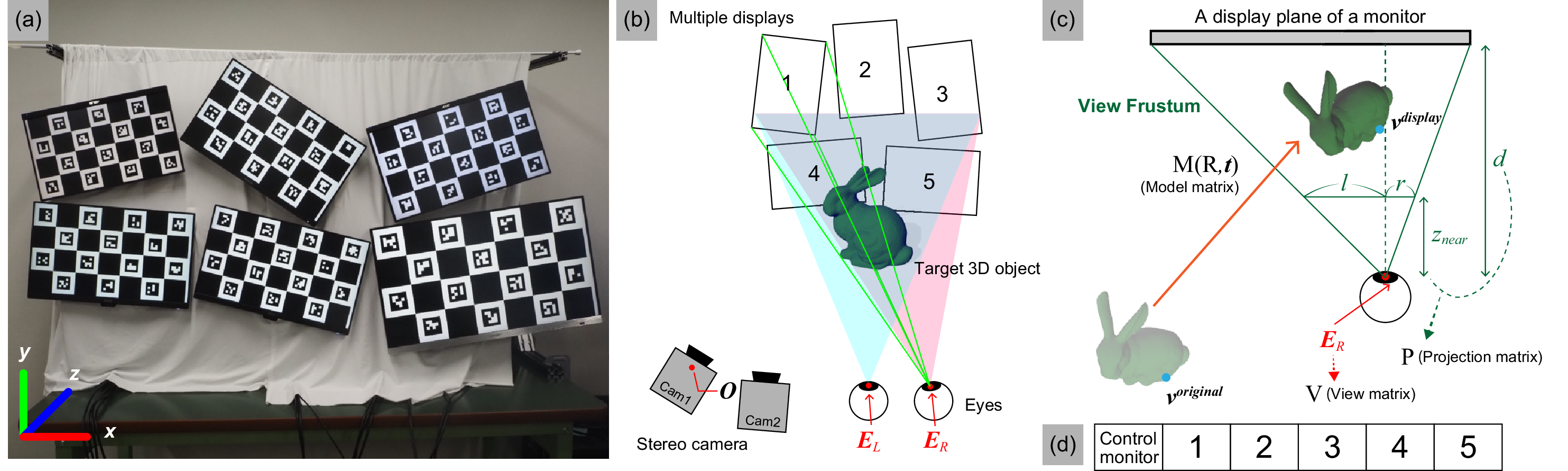}
    \caption{(a) Appearance of positional calibration results using ChArUco \cite{charuco}. (b) The overview of perspective projection for multiple monitors to render 3D images across multiple monitors. The main viewpoint of stereo camera $\bm{O}$ is designated as the coordinate origin. (c) The schematics of view frustum defined to realize perspective projection for each monitor and each eye. (d) The schematics of a graphics window that easily synchronizes multiple monitors connected to one computer.}
    \label{fig:calib-3d-rendering}
\end{figure*}

\section{System Description of BrickDisplay}\label{sec:system}

To investigate the feasibility of inducing perceptual transparency using multiple monitors, it is essential to first establish a system that can physically integrate multiple displays and present a coherent 3D image. This section describes the technological foundation of BrickDisplay, which is based on a two-stage processing pipeline. The first stage, performed as a prior preparation, involves positional and optical calibration to unify the displays. The second stage consists of per-frame processing for 3D rendering across the monitors. 
These procedures are essential for maintaining the coherence of the image between monitors and consequently for inducing perceptual transparency.

\subsection{Calibration}\label{sec:calib}


The prior preparation involves (1) positional calibration, which ensures the consistent rendering of 3D images across multiple monitors, and (2) optical calibration, which matches the color gamut among multiple monitors and estimates the monitor's linearity characteristics. 




\subsubsection{Positional calibration}\label{sec:pos-calib}

We enabled estimating each monitor's posture (rotation $\rm{R}$ and translation $\bm{t}$) by presenting a ChArUco \cite{charuco}, a checkerboard pattern with ArUco markers, as shown in Fig. \ref{fig:calib-3d-rendering}(a), with the prior knowledge of the pixel map of ChArUco and the monitor's actual size and resolution. Practically, the monitor's actual size and resolution can be automatically obtained through programs, so this procedure is completely automated without prior measurement of monitor sizes. Using ChArUco not only allows for the calibration of partially visible patterns, but also enables identification of each monitor.

\subsubsection{Color gamut calibration}


Each monitor is individually calibrated using a commercial colorimeter, such as the Spyder X2 Ultra (Datacolor), to improve color consistency across the multiple monitors. 
The procedure used with the Spyder X2 Ultra is as follows. 
The same calibration targets are used for all monitors: a white point of 6500 K, a gamma of 2.2, and a luminance of 120 cd/m\(^2\). 
The calibration software then measures color patches displayed on each monitor and generates monitor-specific correction profiles so that the monitors approach these common target values. 
Finally, the resulting calibration is applied at the OS/GPU display-output level before running the OpenGL renderer. 




\subsection{3D Rendering across multiple monitors}



The consistent 3D images rendering across multiple monitors is conducted per frame, which renders binocular parallax images for each monitor. In this paper, anaglyph binocular parallax images are rendered as the easiest way to present stereoscopic images in general-purpose monitors.

Providing the orientations (rotation $R$ and translation $\bm{t}$) of each monitor in the camera coordinate system, obtained in the calibration phase (Section \ref{sec:calib}), and assuming the arbitrary viewpoint positions of the left and right eyes ($\bm{E}_{L/R}$), the spatial relationships among the multiple monitors, viewpoints, and the 3D object to be rendered can be established, as depicted in Fig. \ref{fig:calib-3d-rendering}(b). Using this setup, the view frustum for each eye and each monitor can be computed, as shown in Fig. \ref{fig:calib-3d-rendering}(c). The view frustum enables a perspective projection rendering from the viewpoint ($\bm{E}_{L/R}$) to the display plane. The projection matrix $\rm{P}$ is formulated as follows using the distance from the viewpoint to the near and far clipping plane, $z_{near}$ and $z_{far}$, and the left/right/top/bottom ratio of image plane from viewpoint, $l,r,t,b$ \cite{konrad};
\begin{equation}
\rm{P} = \begin{bmatrix}
\frac{2\cdot z_{near}}{r-l} & 0 & \frac{r+l}{r-l} & 0 \\
0 & \frac{2\cdot z_{near}}{t-b} & \frac{t+b}{t-b} & 0 \\
0 & 0 & \frac{-(z_{far}+z_{near})}{z_{far}-z_{near}} & \frac{-2\cdot z_{far}\cdot z_{near}}{z_{far}-z_{near}} \\
0 & 0 & -1 & 0 \\
\end{bmatrix}.
\end{equation}
Cooperating model matrix $\rm{M}$ and view matrix $\rm{V}$, which denote the orientation of the rendered object and viewpoint, respectively, the object's vertex in the display coordinates, $\bm{v}^{display}$, is converted from that in the camera coordinate, $\bm{v}^{original}$, as below;
\begin{equation}\label{eq:mvp}
\bm{v}^{display} = \mathrm{P}\cdot \mathrm{V}\cdot \mathrm{M} \cdot \bm{v}^{original}.
\end{equation}
Note that this computation is also applicable to non-coplanar monitor configurations, as it only requires the rotation matrix $R$ and translation vector $\bm{t}$ of each monitor.

Then, consistent stereoscopic images are rendered across multiple monitors using Eq.~(\ref{eq:mvp}) and the standard red/cyan anaglyph composition method described below. For each monitor, each image of the left- and right-eye viewpoints is drawn as grayscale images into separate frame buffers, $I_{\mathrm{L}}$ and $I_{\mathrm{R}}$, respectively. The two images are then composited into the anaglyph image $I_{\mathrm{anaglyph}}$, which is directly rendered to the graphics window spanning the monitors. In this process, the three RGB channels (red, green, blue) of the left-eye image $I_L$ and the right-eye image $I_R$ are combined as follows:
\begin{equation}
I_{\mathrm{anaglyph}} = I_L \odot (1,0,0) + I_R \odot (0,1,1),
\end{equation}
where \(\odot\) denotes channel-wise multiplication.
\subsubsection{Synchronization} 
All the monitors should be synchronized, especially when video images are rendered. 
When the monitors are connected to the same computer, synchronization can be achieved by creating a single graphics window spanning all monitors, as illustrated in Fig.~\ref{fig:calib-3d-rendering}(d), and refreshing the entire window at once. 
This was the approach used in our system. When monitors are connected to different computers, however, synchronization requires a wired or wireless connection among them. 

\subsubsection{Anaglyph 3D glasses}
To allow observers to perceive the 3D anaglyph-rendered image as separate left- and right-eye views, anaglyph 3D glasses with minimal crosstalk are required. Crosstalk levels for various anaglyph filters on conventional monitors have been evaluated in previous work \cite{woods2010comparing}. Based on these results, we used the optical filters reported to exhibit the lowest crosstalk on conventional monitors: Edmund Optics \#30-634 for the red filter and Edmund Optics \#39-912 for the cyan filter.

\subsection{Image-Intensity Scaling Methods for PT}\label{sec:intensity_scaling}
To intentionally induce PT, the BrickDisplay system incorporates several image-intensity scaling methods designed to control the luminance relationship between the target surface, the physical gaps between monitors, and the image background displayed on the monitors. The effectiveness of these methods is quantitatively evaluated in Sec. \ref{sec:eval-PT}. 

We manipulate the normalized intensity of each display, hereafter referred to simply as intensity ($I$; $0 \leq I \leq 1$). The intensity $I$ denotes the display input level after monitor-specific linearity correction based on normalized camera-measured intensity, rather than the raw pixel command value. Therefore, $I$ was treated as a linear proxy for the relative luminance $Y$ of the display output. Furthermore, under fixed viewing conditions, luminance $Y$ ($0\leq Y \leq Y_n$) and lightness $L^*$ ($0\leq L^*\leq 100)$ have a monotonic relationship, as described by the following CIE 1976 lightness equation (Eq. (\ref{eq:CIE1976})) \cite{schanda2007colorimetry}:
\begin{equation}\label{eq:CIE1976}
L^{\ast} = \begin{cases}
\left(\dfrac{29}{3}\right)^3 \dfrac{Y}{Y_n},
& \dfrac{Y}{Y_n} \leq \left(\dfrac{6}{29}\right)^3,\\
116\left(\dfrac{Y}{Y_n}\right)^{1/3} - 16,
& \dfrac{Y}{Y_n} > \left(\dfrac{6}{29}\right)^3,
\end{cases}
\end{equation}
where $Y_n$ is the experimental reference white. Specifically, a single common reference white $Y_n$ was defined across the entire monitor array, corresponding to the maximum white-screen luminance in the setup (see Appendix \ref{sec:app-target-gap-contrast}). 
Thus, manipulating image intensity $I$ was expected to monotonically change luminance $Y$, thereby indirectly controlling lightness $L^*$.


\paragraph{Background Color Selection (OW and OB)}
Perceptual transparency (PT) occurs when the target's lightness is positioned between that of the physical gap and the image background. The simplest method to facilitate this condition without altering the target's texture is to strategically select the background color. We define two such approaches: \textbf{Original-White (OW)}, which uses a white background ($I=1$) to establish PT with dark physical gaps, and \textbf{Original-Black (OB)}, which uses a black background ($I=0$) for bright gaps.

\paragraph{Global Scaling (GS)}
This method uniformly adjusts the normalized image intensity of the entire target image. For instance, the intensity range of the target can be globally rescaled from its original range (e.g., $0\leq I\leq 1$) to a higher range (e.g., $0.5\leq I\leq 1$). This ensures that the target is always brighter than a dark or mid-level gap, increasing the likelihood of satisfying the PT condition across the entire object, at the cost of reduced image contrast. 

Practically, the monitor's measured luminance spanned from 0.283 to 117.1 cd/m$^2$ (see Section \ref{sec:monitors}), whereas the gap texture tested in this study exhibited a maximum luminance of 8.06 cd/m$^2$ (see Section \ref{sec:GT}). Consequently, mapping the full normalized image intensity range of $0\leq I \leq 1$ to the display would produce image regions with lower luminance than the gap texture, thereby violating the PT condition with a white background. To prevent this, the proposed GS remaps the image to the intensity range of $0.5 \leq I \leq 1$. Assuming monitor linearity, this ensured that the luminance of any displayed image region exceeded the maximum luminance of the gap texture.

\paragraph{Local Scaling (LS)}
Unlike the conservative Global Scaling (GS) method, which can reduce overall image contrast, Local Scaling (LS) adopts a local-region approach. It adaptively modifies image intensity based on nearby physical gaps to satisfy the PT condition while better preserving the contrast and appearance of the original image. 
Specifically, using calibration images of the monitors captured through red and cyan filters, this method computes a spatial correction filter for each monitor. This filter adjusts the image intensity only in the display regions near the monitor edges to satisfy the PT condition relative to the adjacent gaps, with the correction smoothly fading out toward the display center. Because the monitor positions and gap luminance are static, 
the calibration only needs to be performed once and can be reused under the same configuration. A detailed description of the algorithm is provided in Appendix \ref{sec:app-LCR}.



\begin{figure*}[ht]
    \centering
    \includegraphics[width=\linewidth]{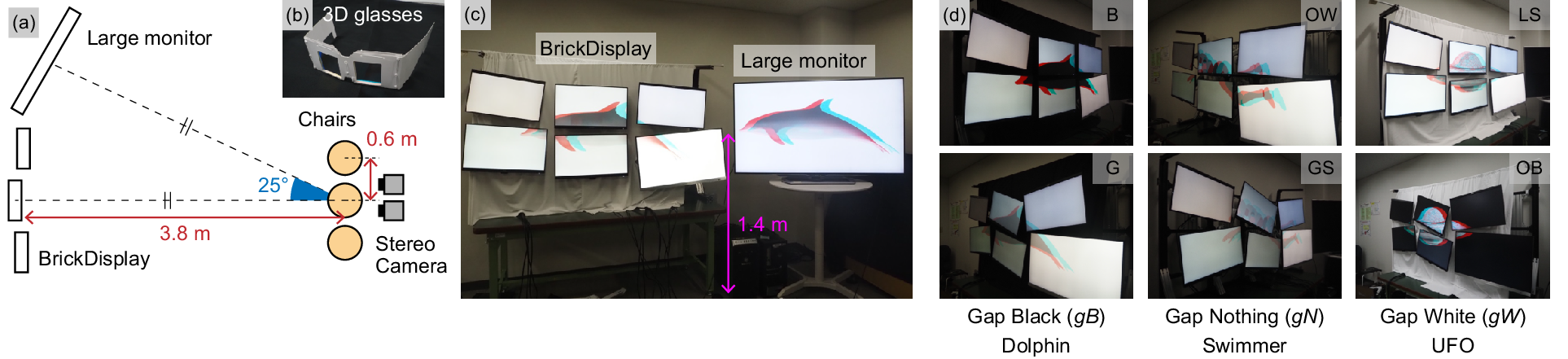}
    \includegraphics[width=0.9\linewidth]{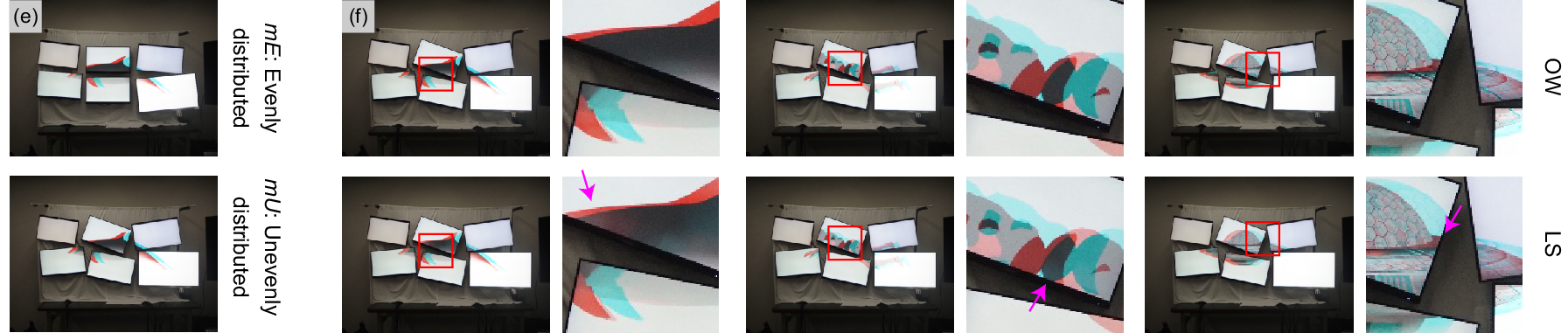}
    \caption{(a) Top view of the evaluation environment. %
(b) Custom-made anaglyph 3D glasses. %
(c) BrickDisplay with white gap cloths and a large monitor, positioned as shown in (a). %
(d) BrickDisplay viewed from positions different from that used for camera calibration (front of the BrickDisplay), using the six scaling methods (B, OW, LS, G, GS, and OB). Target completion appears to be preserved owing to the highly accurate positional calibration. %
(e) Two monitor alignments: even (\textit{mE}) and uneven (\textit{mU}). %
(f) Visual difference between OW and LS, shown with an enlarged view.}
    \label{fig:environment}
\end{figure*}

\section{System implementation of BrickDisplay}\label{sec:eval-pos}
This section describes the implementation of an actual BrickDisplay system and confirms its technical validity prior to the user studies.

\subsection{System description}

\subsubsection{Monitors' configuration}\label{sec:monitors}

As shown in Fig. \ref{fig:environment}(c), the BrickDisplay used in the experiment comprised six liquid-crystal displays (LCDs): one JAPANNEXT JN-IPC320FLUHDR (32"), two BenQ GW2480-B (23.8"), one PHILIPS 243V7QDAB/11 (23.8"), one Acer XV252QFbmiiprx (24.5"), and one ASUS VP229HE (21.5"). All monitors operated at 30 fps, had a resolution of 1920$\times$1080 px, and used IPS panels for wide viewing angles. After color-gamut calibration, the average luminance range was $0.283 \pm 0.195$–$117.1 \pm 73.6$ cd/m$^2$ (individual ranges are given in Table \ref{tbl:monitor-luminance-range} in the Appendix). The display was positioned 3.8 m in front of the participants (Fig. \ref{fig:environment}(a), (c)).

Positional and linearity calibration of the monitors was performed using two pre-calibrated Ximea MQ013RG-ON cameras (1280$\times$1024 px). Color-gamut calibration was carried out with a Datacolor Spyder X2 Ultra. The experimental setup was driven by a GALLERIA ZA9C-R38 (Windows 10 Pro, Intel Core-i9 12900K) equipped with two NVIDIA T1000 GPUs (8 GB GDDR6 each, supporting up to four monitors per GPU). The control program was developed in C++17 using GLFW and Visual Studio 2019.

For this study, the monitors were arranged to be as coplanar as possible, ensuring image coherence and facilitating modal completion across displays from viewing positions other than the calibration camera. Each monitor was mounted on an aluminum frame with white Ergotron LX Wall Monitor Arms (45-243-216), allowing flexible adjustment of position and orientation. The detailed monitor geometry and aluminum frame structure are shown in Appendix \ref{sec:app-monitor-pos} and \ref{sec:app-mounting}.

\subsubsection{Anaglyph filters}\label{sec:anaglyph-filters}

Anaglyph red and cyan filters from Edmund Optics (\#30-634 and \#39-912) were used, which have been reported to offer among the highest performance for eliminating crosstalk in anaglyph 3D \cite{woods2010comparing}. Custom 3D glasses were fabricated, and the filters were mounted on them, as shown in Fig. \ref{fig:environment}(b) (see Appendix \ref{sec:app-anaglyph-3d-glasses} for the detailed fabrication procedure).

These red and cyan filters were also attached to the left and right cameras, respectively, to simulate left- and right-eye viewing through the 3D glasses. Applying the filters to the cameras was considered to have no substantial effect on positional calibration.

Crosstalk was calculated from five luminance measurements per screen condition and monitor (per-monitor luminance and crosstalk values are provided in Appendix Table \ref{tbl:crosstalk}). Mean crosstalk across monitors was 1.245 $\pm$ 0.327\% (cyan filter) and 6.514 $\pm$ 1.365\% (red filter; mean $\pm$ SD), comparable in order of magnitude to the 3DG70 condition reported by Woods et al. \cite{woods2010comparing} (Table 3). Although crosstalk was unlikely to critically compromise stereoscopic presentation, residual crosstalk, particularly for the red filter, remains a limitation.

\subsection{Evaluation of positional calibration}

The positional calibration of the BrickDisplay was performed using a method based on ChArUco \cite{charuco}, as described in Sec. \ref{sec:system}. The ChArUco checkerboard pattern consisted of 4 × 7 squares, with ArUco markers from a 4×4 dictionary embedded in the white squares, each occupying 3/5 of the square side length. The pattern was generated and detected using OpenCV 3.4.12. The ChArUco board was resized to fit the shorter side of the monitor while preserving the aspect ratio of the checkerboard pattern. Since the shorter side of the monitor was 1080 pixels and the board contained four squares along that direction, each square had a side length of 270 pixels.

The ChArUco-based calibration is a well-established and extensively validated approach for multiple-camera calibration \cite{lin2022research,roshan2024geometric}. 
Consequently, rather than conducting a formal quantitative evaluation of the calibration accuracy, we focused on verifying the overall spatial consistency achieved by the system. 
To this end, we performed two qualitative checks. First, we visually inspected the display setup by capturing photographs from various viewing positions that differed from the calibration camera position (Fig. \ref{fig:environment}(d)). Second, to make potential geometric discontinuities across monitor boundaries easier to inspect than with natural object stimuli, we rendered a rectilinear grid based on the monitor poses measured during the perceptual experiments reported in Secs. \ref{sec:eval-PT} and \ref{sec:presence-condition} (summarized in Appendix Figs. \ref{fig:monitor-geometry} and \ref{fig:monitor-grid}). Both the physical photographs and the grid visualization confirmed that the presented imagery and lines remained generally continuous and approximately parallel across adjacent monitors. Although small residual deviations inevitably remained because the heterogeneous monitors were manually adjusted and were not strictly coplanar, these qualitative checks demonstrate that visual continuity was sufficiently maintained, thereby supporting the validity of the calibrated monitor poses for the subsequent perceptual experiments.




\section{Evaluation on the protruding and completion effects induced in BrickDisplay}\label{sec:eval-PT}
To determine the optimal conditions for achieving PT in the BrickDisplay system, we conducted a user study to systematically evaluate how various factors influence the perceived protrusion and completion of the 3D images.

\subsection{Stimuli}\label{sec:eval-PT-stimuli}

The target stimuli were 3D images of a dolphin (free license), a swimmer (provided by Adobe Mixamo), and a UFO (free license), each of which was named Dolphin, Swimmer, and UFO, respectively. They were selected as the typical images that are supposed to be presented in BrickDisplay: animal, human, and inorganic material, respectively. To ensure a valid comparison with a non-segmented reference image, the stimuli were sized to fit within a single large monitor (see Sec. \ref{sec:PT-apparatus} for details). The resulting apparent sizes (width$\times$height) were approximately 1.40$\times$0.40 m ($20.87\times 6.03^\circ$ visual angle), 1.20$\times$0.40 m ($17.95\times 6.03^\circ$), and 1.00$\times$0.43 m ($14.99\times 6.48^\circ$), respectively.

\subsection{Condition}\label{sec:condition}

In the experiment, we manipulated five factors: the scaling method for the target images, the texture of the gap between monitors, the alignment of the monitors, the target 3D image, and its animation. The levels of each factor were selected to evaluate the practical feasibility of BrickDisplay and establish initial design heuristics for key implementation choices.
All target 3D images were presented such that the centroid of each target polygon mesh had a constant disparity of 1$^\circ$, making them appear to protrude from the monitors. A large monitor was also used to present the complete, non-segmented image as a reference.

\subsubsection{Target and animation}
The three target 3D images described in Sec.~\ref{sec:eval-PT-stimuli} (Dolphin, Swimmer, and UFO) were used. Each target was presented in two animation modes: animated or static.
In the animated condition, the type of temporal change depended on the target. The Dolphin included non-rigid object animation, in which its head and tail moved up and down. The Swimmer included non-rigid object animation corresponding to a swimming motion. The UFO included rigid-body motion of the whole object, including rotation and tilting. In the static condition, a representative frame of the corresponding dynamic stimulus was presented without temporal change.

\subsubsection{Scaling method}
The images were rendered using the six scaling methods summarized in Table \ref{tbl:scaling-label}. Four of these (OW, LS, GS, and OB) are described in detail in Sec. \ref{sec:intensity_scaling}, while the remaining two are simple single-color conditions (B: Black and G: Gray).
The approximate order of target intensity is B$<$OW$=$OB$<$LS$<$G$<$GS. 
The background normalized intensity was 1 (white) except for OB (0, black). 
All the target stimuli in six scaling modes are shown in Fig. \ref{fig:environment}(d).

\begin{table}[]
    \centering
    \footnotesize
    \caption{List of six scaling methods}
    \begin{tabular}{cp{24mm}p{46mm}} 
         B & Black & \hspace{-2mm}\begin{tabular}{l}The entire surface of the target is\\completely black\\(normalized intensity $I=0$)\end{tabular}\hspace{-2mm}\\ \midrule
         OW & \hspace{-2mm}\begin{tabular}{l}Original with\\White background\end{tabular} & \hspace{-2mm}\begin{tabular}{l}Original target texture with\\white background\end{tabular}\\ \midrule
         LS & Local Scaling & \hspace{-2mm}\begin{tabular}{l}Local-scaling rendering is performed for\\the target according to Appendix \ref{sec:app-LCR}.\end{tabular} \\ \midrule
         G & Gray & \hspace{-2mm}\begin{tabular}{l}The entire surface of the target is\\completely gray ($I=0.5$) representing \\
         the midpoint between black ($I=0$)\\and white ($I=1$) on the monitor.
         \end{tabular}\\\midrule
         GS & Global Scaling & \hspace{-2mm}\begin{tabular}{l}The intensity range of the target was \\globally rescaled from $0 \leq I \leq 1$ to\\
         $0.5 \leq I \leq 1$, which makes low contrast \\while having a higher possibility of\\establishing PT.\\ 
         The lower bound of the rescaled range\\was matched to the lightness of G.\end{tabular}\\ \midrule
         OB & \hspace{-2mm}\begin{tabular}{l}Original with\\Black background\end{tabular}\hspace{-2mm} & \hspace{-2mm}\begin{tabular}{l}The target itself is the same as OW, \\but its background in the monitor is\\black, ($I=0$) where the PT is\\theoretically difficult to establish for\\the dim gap. \end{tabular}\\ 
    \end{tabular}
    \label{tbl:scaling-label}
\end{table}


\subsubsection{Gap texture}\label{sec:GT}
To investigate the effect of the background visible between the monitors, we prepared three gap texture conditions: a black gap cloth (\textit{gB}), a white gap cloth (\textit{gW}), and no cloth (\textit{gN}). The clothes were made of a highly stretchable matte fabric (Lycra) positioned behind the monitors. To minimize shadows on the white cloth, it was secured to the back of the monitors with Velcro. In the \textit{gN} condition, the background consisted of the aluminum monitor supports and a beige wall with shadows cast by the monitors. The average luminance for these conditions was 0.18 ± 0.08 cd/m$^2$ for \textit{gB}, 4.37 ± 3.37 cd/m$^2$ for \textit{gN}, and 8.06 ± 2.19 cd/m$^2$ for \textit{gW}. These values, measured with a colorimeter (KONICA MINOLTA CS-160), confirm that the luminance levels across the three conditions were approximately evenly spaced.




\subsubsection{Monitor alignment}\label{sec:MA}
Two monitor alignments—\textit{mE} (even) and \textit{mU} (uneven)—were prepared, both designed to have nearly the same average gap width. In \textit{mE}, the gap width between monitors was uniform across almost all positions, whereas in \textit{mU} it was intentionally varied. The gap width, measured using an image-processing method, was 
$77.23 \pm 22.10$ mm
($1.164 \pm 0.333^\circ$ visual angle) for \textit{mE}, and 
$72.52 \pm 29.90$ mm
($1.093 \pm 0.451^\circ$ visual angle) for \textit{mU}, based on 30 trials each. 
The detailed gap-width measurement procedure and results are provided in Appendix \ref{sec:app-gap-width} (Figs. \ref{fig:gap-dist-calc} and \ref{fig:gap-dist-summary}), and the measured monitor geometries are shown in Appendix \ref{sec:app-monitor-pos} (Fig. \ref{fig:monitor-geometry}).
These alignments were recorded with a camera prior to the experiment, and the experimenter adjusted the monitors to match the pre-recorded layout displayed on a GUI on each monitor during the experiment.

\subsubsection{Target-Gap Lightness Contrast}

The establishment of perceptual transparency (PT) is strongly influenced by the relative lightness of the target, background, and gap. As a reference indicator of the extent to which the PT condition was satisfied on average, we calculated the lightness difference between the target and the gap, 
\begin{equation}
\Delta L^\mathrm{*}_{\mathrm{tg}} = L^\mathrm{*}_{\mathrm{target}} - L^\mathrm{*}_{\mathrm{gap}},
\end{equation}
from images captured through the cyan filter using the CIE1976 equation (Eq. (\ref{eq:CIE1976})). Here, we used the cyan-filtered images as a representative measurement. The calculation method is described in Appendix \ref{sec:app-target-gap-contrast}. 

In general, PT is established when the lightness of the target lies between that of the background and the gap. For the white-background conditions, used in all conditions except OB, $\Delta L^\mathrm{*}_{\mathrm{tg}} > 0$ suggests that the PT condition was satisfied on average. By contrast, for the black-background condition, namely OB, $\Delta L^\mathrm{*}_{\mathrm{tg}} < 0$ suggests that the PT condition was satisfied on average. It should be noted that, for the LS method, which locally adjusts image intensity to satisfy the PT condition according to the nearby gap luminance, this global average serves only as a rough indicator.

\begin{figure}
    \centering
    \includegraphics[width=\linewidth]{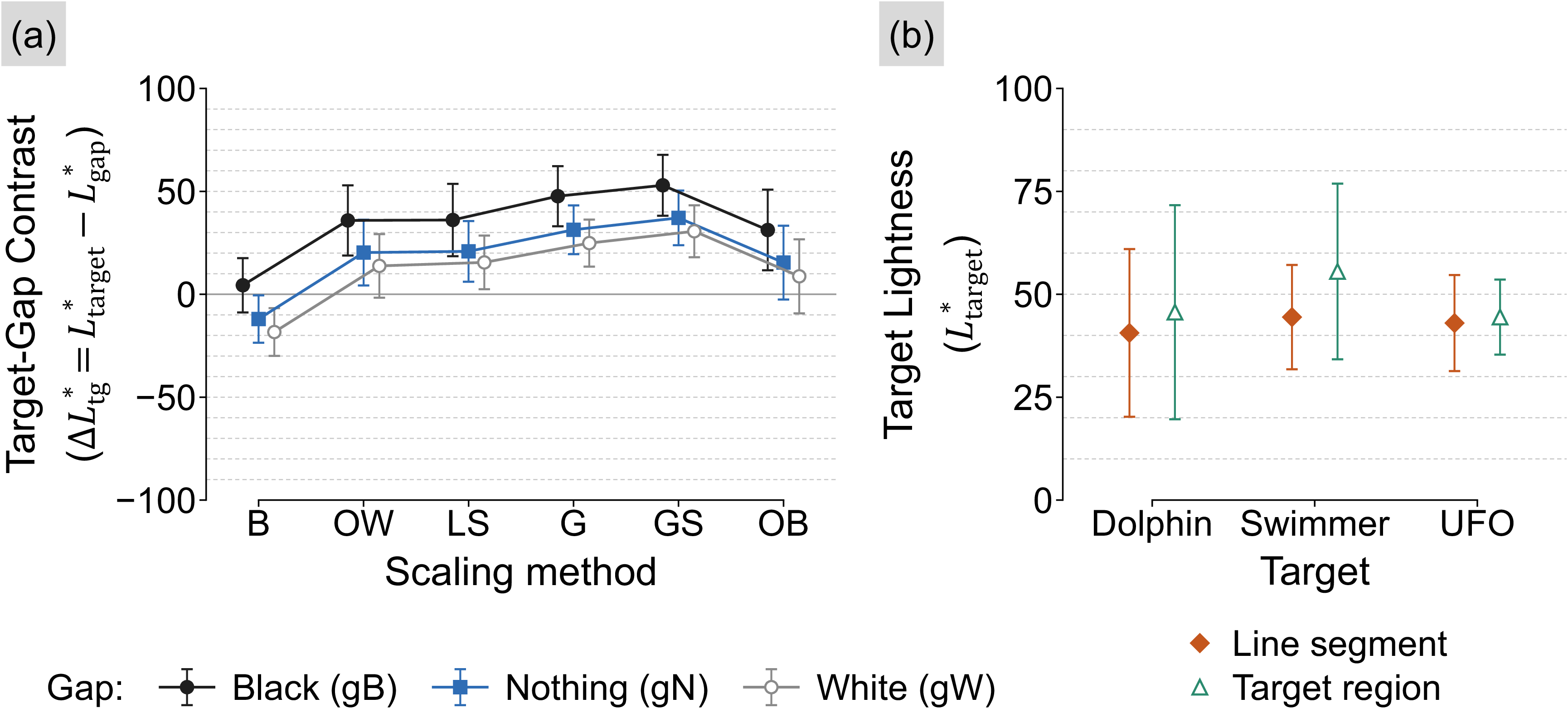}
    \caption{(a) Statistics of the lightness difference ($\Delta L^\mathrm{*}_{\mathrm{tg}}$) between the target and the gap for various gap textures and target scaling methods, measured from images captured through the cyan filter using Eq. (\ref{eq:CIE1976}). The calculation method for this lightness difference is described in Appendix \ref{sec:app-target-gap-contrast}. (b) Mean target lightness ($L^*_{\mathrm{target}}$) under OW, sampled along the lines (orange diamonds) or within the target regions (green triangles; Appendix \ref{sec:app-target-gap-contrast}). Means and error bars (SDs) are computed across pixels and repeated measurements from all experimental sessions, monitor-alignment conditions, and gap textures.}
    \label{fig:gap-contrast}
\end{figure}

The results are shown in Fig. \ref{fig:gap-contrast} (a). 
For the conditions with a white background, the scaling methods brighter than B (OW, LS, G, and GS) satisfied the PT-related condition, $\Delta L^\mathrm{*}_{\mathrm{tg}} > 0$, on average for all gap textures. 
However, this does not imply that the PT condition was satisfied uniformly. As the gap texture became brighter, the target-gap lightness difference became smaller, increasing the likelihood that the PT condition was locally violated. The scaling methods also changed this margin as intended: GS produced the largest positive $\Delta L^*_{tg}$, whereas OW remained closer to zero and was therefore more susceptible to local violations, especially with brighter gap textures. 
In contrast, for B, the condition was satisfied with the black gap texture (\textit{gB}), but was violated on average for the uncovered-gap and white gap textures (\textit{gN} and \textit{gW}), where $\Delta L^\mathrm{*}_{\mathrm{tg}} < 0$. For the black-background condition, namely OB, the PT-related condition was violated on average for all gap textures, as $\Delta L^\mathrm{*}_{\mathrm{tg}} > 0$, whereas $\Delta L^\mathrm{*}_{\mathrm{tg}} < 0$ would be required.

This tendency is consistent with the fact that the average luminance range of the gap textures was relatively limited, ranging from 0.18 to 8.06 cd/m$^2$, whereas the display luminance covered a much wider range, from 0.283 to 117.1 cd/m$^2$ on average. Thus, under white-background conditions, brighter target-scaling methods provide a more favorable lightness relationship among the background, target, and gap texture for satisfying the PT condition. In contrast, when the entire target region is black, as in B, satisfying the PT condition becomes more challenging unless the gap texture is sufficiently dark. 
As shown in Fig. \ref{fig:gap-contrast}(b), the mean target lightness measured along the sampling lines differed little among Dolphin, Swimmer, and UFO, suggesting that differences in target lightness had a limited impact on PT. The lightness values averaged over the entire target regions are also shown for reference.

\subsection{Participants}

Twenty participants (ages 20–38; $M$ = 25.63, $SD$ = 5.84; 10 females) were recruited through voluntary response sampling. All participants had normal 20/20 vision, either unaided or corrected with soft or hard contact lenses. 
Participants wore the custom anaglyph glasses like ordinary eyeglasses, allowing slight variations in filter distance and tilt due to facial geometry and wearing posture. These parameters were not strictly controlled, reflecting the study's focus on practical viewing conditions.

Prior to the experiment, stereo vision was assessed using a stereoscopic Dolphin target scaled with B, OW, and G, presented on the large display with a black gap texture (\textit{gB}) while wearing anaglyph 3D glasses. Participants were verbally asked whether the target appeared to protrude from the display. One participant reported that he or she could not perceive the target as protruding in 3D and was therefore excluded from the analysis, resulting in a final sample of 19 participants.

All participants were naïve to the purpose of the experiment. Although several preliminary experiments had been conducted previously for this study, none of the participants had prior experience in such experiments. The experimental protocol was approved by the Research Ethics Committee of our organization and was conducted in accordance with the ethical standards of the Declaration of Helsinki. (The same applied to the subsequent experiments.)

The same participants completed both the present PT experiment and the subsequent presence experiment (Sec. \ref{sec:Presence}). An a priori power analysis for the statistically more demanding presence experiment indicated a required sample size of 19 (G*Power 3.1.9.7; repeated-measures ANOVA, Cohen's \(f = 0.25/\sqrt{1-0.5} = 0.35\), \(\alpha = 0.05\), power \(= 0.8\), two measurements, one group, \(\epsilon = 1\)). We recruited 20 participants to allow for screening exclusions. For the present PT experiment, a sensitivity analysis with \(N = 19\) indicated a minimum detectable effect size of \(f = 0.1683\) (\(\alpha = 0.05\), power \(= 0.8\); Cohen's \(f\) divided by \(\sqrt{2}\) for repeated measures).

\subsection{Apparatus and Setup}\label{sec:PT-apparatus}
A maximum of three participants took part in the experiment simultaneously. They were seated side-by-side with a 60 cm spacing, as shown in Fig. \ref{fig:environment}(a), and placed their keyboards on their laps. If fewer than three participants were present, they were instructed to sit in one of the three seats in the following order of priority: center, upper, and lower. The BrickDisplay was positioned 3.8 m in front of them. 
The height of the center of the BrickDisplay array was approximately 1.4 m from the floor. Participants’ seated eye height was not fixed but was approximately 1.1–1.3 m, corresponding to a vertical offset of approximately 0.1–0.3 m from the display center, or an upward viewing angle of approximately 1.5$^\circ$–4.5$^\circ$.

A large monitor (SHARP LC-60US40, 1331 × 748 mm, 3920 × 2160 px) was used to present the complete, non-segmented image as a reference for assessing the depth and completion effects. This monitor was installed to the right of the BrickDisplay at a 25$^\circ$ angle, at the same 3.8 m distance from the participants, as shown in Fig. \ref{fig:environment}(a) and (c).


\subsection{Conditions}\label{sec:PT-condition}
The experiment used a block design with three target stimuli (Dolphin, Swimmer, UFO), six scaling modes (B, OW, LS, G, GS, OB), two animation modes (animated and static), three gap textures (\textit{gB}, \textit{gN}, \textit{gW}), and two monitor alignments (\textit{mE}, \textit{mU}). 
Because changing the gap texture and monitor alignment on a trial-by-trial basis was impractical, these two factors were manipulated between blocks. 
Specifically, the main experiment was divided into six blocks, each corresponding to one combination of gap texture and monitor alignment. 
Within each block, the presentation order of the target stimuli, scaling modes, and animation modes was randomized using the Mersenne Twister algorithm. 
The order of the six blocks, that is, the order in which the gap texture and monitor alignment combinations were presented, was also randomized using the same algorithm. 
This randomization was performed separately for each participant group of up to three participants.

Each block consisted of 72 trials, corresponding to two repetitions of the 36 combinations of target stimulus, scaling mode, and animation mode. 
Thus, each participant completed a total of $(3 \times 6 \times 2) \times (3 \times 2) \times 2 = 432$ trials. 
The total experimental duration was approximately three hours, including breaks.



\subsection{Questionnaire Design}\label{sec:PT-questionnaire}

The participants answered two questions about the presented 3D image on the BrickDisplay while referring to the 3D image presented on the large monitor:

\begin{description}
\item[Q1 \textbf{[Protrusion (P)]}] Did the entire surface of the target image appear to protrude from the monitors?
\item[Q2 \textbf{[Completion (C)]}] Did you feel as if the gaps between the monitors were filled by imagery that did not physically exist?
\end{description}
These two questions were designed to capture complementary aspects of PT in BrickDisplay. Q1 assessed perceived protrusion, namely whether the target surface was perceived as being located in front of the monitor plane. This question was intended to capture the depth-ordering or layer-separation aspect of PT, in which the target is perceptually separated from the physical display surface and appears as a foreground layer. Q2 assessed perceived completion and gap-filling, namely whether the physically absent regions between monitors were perceptually filled by imagery. This question was motivated by perceptual completion and filling-in, in which the visual system interpolates missing visual information across regions where no corresponding physical input is present \cite{Pessoa1998FillingIn,Weil2011FillingIn}. Thus, Q1 and Q2 were not intended to represent statistically independent latent factors, but rather complementary operational measures of two theoretically distinct aspects of the PT experience.

Participants responded using a five-point Likert scale via keyboard. For Q1 (Protrusion), the scale represented the perceived degree of protrusion, ranging from 1, where the image appeared recessed at or behind the display surface, to 5, where it appeared to protrude to a degree comparable to the large-display condition. For Q2 (Completion), the scale represented the perceived degree of image continuity, ranging from 1, where the image appeared completely fragmented across the monitors, to 5, where it appeared connected to a degree comparable to the large-display condition. In both items, 3 indicated an intermediate state, and 2 and 4 represented intermediate levels between 1 and 3 and between 3 and 5, respectively. The experimenter explained these scale definitions to each participant before the practice trials, and then confirmed that they understood the response method before the main trials.

\subsection{Procedure}\label{sec:PT-procedure}

Before the experiment, we provided a brief calibration to establish a common interpretation of the task. Under the condition most favorable to PT (i.e., the black gap texture, \textit{gB}) the experimenter demonstrated how adjusting the luminance of the target and the background yields a perceptually completed 3D image across monitors (modal completion). This procedure aligned participants' internal criteria for ``protruding'' and ``completion'' and reduced between-participant variability that could otherwise compromise the study. Following this calibration, a practice session was conducted to familiarize participants with the trial flow and rating procedure. The session comprised $3$ (targets) $\times$ $6$ (scaling modes) $\times$ $2$ (animation modes) $=$ 36 trials, using the black gap texture (\textit{gB}) and the monitor alignment used in the first trial of the main experiment. 

Each trial proceeded as follows: First, the participants viewed the 3D image on the large monitor for 5 s, which served as the reference for image depth and completion. After a 1 s interval, they viewed the corresponding 3D image on the BrickDisplay—designed to have the same size and depth—for 5 s. 
The image then disappeared, and the participants answered two questions about the presented 3D image on the BrickDisplay (see Sec. \ref{sec:PT-questionnaire}), which were translated into the participants’ common native language, and were presented on the large monitor with a white background. Participants responded using a five-point Likert scale via keyboard (the response distribution in Fig. \ref{fig:answer-distribution}(a) in the Appendix suggests that participants used the scale meaningfully.) 
The participant IDs (1–3) were displayed on the monitor and disappeared once a response was submitted. This served solely as feedback that a response had been recorded; participants were not able to revise their answers. Once all participants had responded to Q1, Q2 was presented. After all participants had answered Q2, a 2 s interval followed before the next trial began.

As described in Sec.~\ref{sec:PT-condition}, the experiment was conducted for each of the six combinations of monitor alignment and gap texture. After each block, a 10-minute break was provided to mitigate fatigue during the long experiment. During this break, the experimenter, the first author, changed the monitor alignment and replaced the gap-texture fabric. Participants were also informed that they could request to stop the experiment at any time (in practice, no participant requested to stop.)


\subsection{Results and discussions}

\begin{figure}[t]
    \centering
    \includegraphics[width=\linewidth]{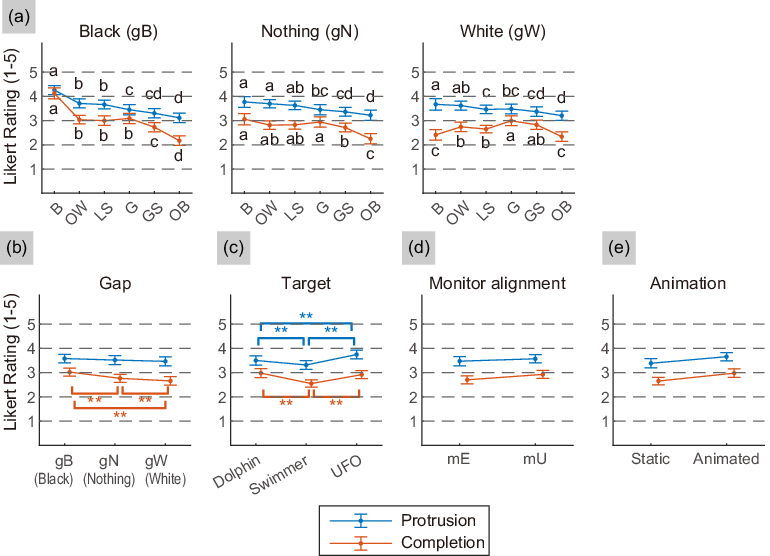}
    \caption{Experimental results for the protruding and completion effects induced in the BrickDisplay (Sec. \ref{sec:eval-PT}), comparing (a) scaling methods, (b) gap textures, (c) target types, (d) monitor alignment, and (e) animations. The error bar indicates a standard error (1SE). (a) The letters above each boxplot indicate the Compact Letter Display (CLD) groupings of conditions with no significant differences, based on the ART-C test \cite{ART-C} with a significance level of $\alpha = 0.05$ and Bonferroni correction. (b-c) Asterisks denote significant differences identified by ART-C post-hoc tests with Bonferroni correction: ** for $p < 0.001$.}
    \label{fig:FilterTest}
\end{figure}

\begin{table*}[t]
    \centering
    \footnotesize	
    \caption{Experimental results for each image effect—protrusion and completion—induced in the BrickDisplay (Sec. \ref{sec:eval-PT}). Significance levels are denoted as ** for $p < 0.001$, * for $p < 0.01$, and $^{\dagger}$ for $p < 0.05$. $df_1$ denotes the numerator degrees of freedom. The denominator degrees of freedom ($df_2$) were 3870 for all $F$ tests. The $F$ tests reported in this table correspond only to the fixed effects. Participant-specific variability was modeled as a random effect, and is therefore not listed as a tested factor.}
    \hspace{-5pt}
    \begin{tabular}{l>{\centering}m{2mm}>{\centering}m{10mm}>{\centering}m{9mm}m{12mm}>{\centering}m{10mm}>{\centering}m{9mm}m{12mm}}
        && \multicolumn{3}{c}{Protrusion} & \multicolumn{3}{c}{Completion} \\  \cmidrule(lr){1-2} \cmidrule(lr){3-5} \cmidrule(lr){6-8}
        Condition & $df_1$ & \textit{F}($df_1$,3870) & \textit{p} & $\eta^2_p$ & \textit{F}($df_1$,3870) & \textit{p} & $\eta^2_p$ \\ \cmidrule(lr){1-2} \cmidrule(lr){3-5} \cmidrule(lr){6-8}

Scaling &  5 & 110.4 & \psss{0.001} & 0.125 & 102.4  & \psss{0.001} & 0.117 \\  
Gap &  2 & 13.1 & \psss{0.001} & 0.007 & 76.7  & \psss{0.001} & 0.038 \\  
Target &  2 & 170.3 & \psss{0.001} & 0.081 & 114.0  & \psss{0.001} & 0.056 \\  
Monitor alignment &  1 & 12.8 & \psss{0.001} & 0.003 & 83.3  & \psss{0.001} & 0.021 \\  
Animation &  1 & 160.2 & \psss{0.001} & 0.040 & 161.9  & \psss{0.001} & 0.040 \\ \cmidrule(lr){1-2} \cmidrule(lr){3-5} \cmidrule(lr){6-8}
Target × Monitor alignment &  2 & 9.0 & \psss{0.001} & 0.005 & 3.4  & \ps{0.033} & 0.002 \\  
Target × Gap &  4 & 3.6 & \pss{0.007} & 0.004 & 1.8 & \mcl{0.130} & 0.002 \\  
Gap × Monitor alignment &  2 & 2.3 & \mcl{0.102} & 0.001 & 0.1 & \mcl{0.863} & $<$0.001 \\  
Target × Scaling &  10 & 8.1 & \psss{0.001} & 0.020 & 2.6 & \pss{0.004} & 0.007 \\  
Scaling × Monitor alignment &  5 & 0.6 & \mcl{0.727}& 0.001 & 2.4  & \ps{0.035} & 0.003 \\  
Gap × Scaling &  10 & 10.1 & \psss{0.001} & 0.025 & 40.9 & \psss{0.001} & 0.096 \\  
Target × Animation &  2 & 12.9 & \psss{0.001} & 0.007 & 9.1 & \psss{0.001} & 0.005 \\  
Animation × Monitor alignment &  1 & 0.3 & \mcl{0.574} & $<$0.001 & 0.0 & \mcl{0.932} & $<$0.001 \\  
Gap × Animation &  2 & 0.5 & \mcl{0.633} & $<$0.001 & 0.3 & \mcl{0.751} & $<$0.001 \\  
Scaling × Animation &  5 & 2.9 & \ps{0.013} & 0.004 & 1.4  & \mcl{0.225} & 0.002 \\ 

    \end{tabular}
    \label{tbl:PT-ART}
\end{table*}

We conducted a five-way analysis of variance (ANOVA) separately for each response variable: protrusion (P) and completion (C), with the participant included as a random effect to account for individual differences. Before the analysis, we applied the aligned rank transformation (ART) \cite{ART} because the normality assumption was violated for both response variables (Kolmogorov--Smirnov test \cite{kolmogorov-smirnov-test}, \textit{p} $<$ 0.05).

The results are summarized in Fig. \ref{fig:FilterTest} and Table \ref{tbl:PT-ART}. All main factors—target, monitor alignment, gap texture, scaling, and animation—showed significant effects ($p < 0.001$) for both P and C. 
Several two-way interactions were also significant, as summarized in Table \ref{tbl:PT-ART}.

The $\eta^2_p$ values in Table \ref{tbl:PT-ART} indicate that scaling had the largest main effects for both protrusion and completion (0.125 and 0.117), suggesting that the target–background–gap luminance relationship was the dominant design factor in this experiment. Target type also showed notable effects, particularly for protrusion (0.081 for P; 0.056 for C), and animation had moderate effects on both responses (0.040 each). In contrast, gap texture and monitor alignment showed smaller, response-dependent effects; gap texture affected completion more than protrusion (0.038 vs. 0.007). Among the interactions, scaling × gap was most notable for completion (0.096), indicating that scaling should be interpreted together with gap texture.

Based on the five-way ANOVA results described above, the following sections examine in more detail the effects of each factor on protrusion and completion. Specifically, post-hoc analyses were conducted for the scaling modes, targets, and gap textures using ART-C \cite{ART-C} with Bonferroni correction.




\subsubsection{Scaling}\label{sec:discuss-scale}
We examined the simple main effects of scaling within each gap texture (Fig. \ref{fig:FilterTest}(a)), considering the target--gap luminance relationship.
Post-hoc comparisons were summarized using compact letter displays (CLDs) \cite{piepho2004algorithm}, where shared letters indicate no significant difference ($\alpha = 0.05$), and alphabetical order corresponds to descending mean scores.

For the protrusion effect (P), higher scores were obtained when the target was dimmer (OW, LS) or completely black (B), for each gap texture. This result can be attributed to the fact that high luminance contrast between a 3D image and its background enhances perceived depth \cite{hibbard2023luminance,ichihara2007contrast}. It is noteworthy that this protrusion was reported even in conditions where the PT requirements were not necessarily met, such as when the gap was white for targets B and OW. This suggests that when binocular disparity cues are strong, they can be a dominant factor in depth perception, causing the object to appear in front even without satisfying the PT conditions. In contrast, the completion effect (C) largely followed PT theory, showing higher scores for single-color targets (B, G): B achieved the highest score with \textit{gB}; both B and G did so with \textit{gN}; and G with \textit{gW}, while the score for B was lowest with \textit{gW}. In the next ranking, excluding \textit{gW}, OW and LS tended to yield higher scores.

LS was designed to establish PT regardless of gap texture, and was expected to be particularly effective in cases where the PT luminance condition is difficult to achieve, such as with \textit{gN} and \textit{gW}. In the case of \textit{gB}, the gaps are black, so LS produced an image identical to OW, making the lack of a significant difference unsurprising. 
However, even in \textit{gN} and \textit{gW}, LS did not significantly outperform OW in either P or C; in fact, it produced significantly lower P scores under \textit{gW} (Fig. \ref{fig:FilterTest}(a)). This may be due to reduced contrast and visual discontinuities introduced by LS (Fig. \ref{fig:environment}(f)). These findings suggest that local image modifications such as LS are not necessarily beneficial under the tested conditions.

In the OB condition, both P and C consistently showed the lowest scores. This is expected because the PT luminance requirement for OB ($\Delta L^*_{\mathrm{tg}} < 0$) was violated on average under all gap conditions (see Fig. \ref{fig:gap-contrast}(a)). This is likely because even bright gaps such as \textit{gW} remained dimmer on average than the target rendered on BrickDisplay's light-emitting monitors.

In summary, high luminance contrast between the target and background is preferred for protrusion effects, while PT establishment relative to gap texture is required for achieving strong completion effects. For completion, single-color targets (B or G) achieved significantly high scores across gap textures; next in rank, OW performed best for \textit{gB} and \textit{gN}. By contrast, GS, OW, and LS performed best for \textit{gW}. These results suggest that while specialized scaling to strictly enforce PT criteria, e.g., LS, is not required; the original texture, OW, is often sufficient. Creating favorable conditions for PT by selecting an appropriate scaling method based on the gap luminance is highly effective.


\subsubsection{Gap texture}\label{sec:discuss-GT}

Although the main effect of gap texture on P was statistically significant, its effect size was very small ($\eta^2_p = 0.007$), making further post-hoc comparisons of limited practical relevance. In contrast, C showed significant differences ($p < 0.001$) across all combinations of gap textures. Both P and C followed the score trend \textit{gB} $>$ \textit{gN} $>$ \textit{gW}, although the differences were much smaller for P.
This trend can be attributed to our experimental conditions, in which most stimuli had a white background. For such stimuli, a darker gap like \textit{gB} was advantageous because it satisfied the PT luminance condition while simultaneously providing high contrast against the target---a factor beneficial for the protrusion effect.


\subsubsection{Target}\label{sec:discuss-target}

The target widths can be roughly ordered as UFO $>$ Dolphin $>$ Swimmer, based on their appearances. From Fig. \ref{fig:FilterTest}(c), P followed this descending order of target width, with all pairwise comparisons between different targets showing significant differences ($p < 0.001$). In contrast, C showed no significant difference between Dolphin and UFO ($t(3870) = 1.858$, $p = 0.190$), suggesting that both targets sufficiently satisfy the PT condition. Swimmer, however, consistently showed significant differences when compared with both Dolphin and UFO ($t(3870) = 13.91$, $p < 0.001$ and $t(3870) = -12.05$, $p < 0.001$, respectively), indicating that thinner objects tend to produce weaker completion effects.

In conclusion, the BrickDisplay exhibits differences in both P and C effects depending on the target, highlighting the importance of appropriate target selection. Overall, thicker objects  with simpler contours tended to yield higher scores for both P and C. A systematic investigation into how these target shape characteristics influence perceptual effects remains an important topic for future work.

\subsubsection{Monitor alignment}\label{sec:discuss-MA}

The two monitor alignments were designed so that the average gap width was matched ($\sim$75 mm; 1.1$^\circ$ visual angle). Nevertheless, from Fig. \ref{fig:FilterTest}(d), \textit{mU} produced significantly higher scores than \textit{mE} for both P ($F(1,3870) = 12.8$, $p < 0.001$) and C ($F(1,3870) = 83.3$, $p < 0.001$). 

\begin{figure}
    \centering
    \includegraphics[width=\linewidth]{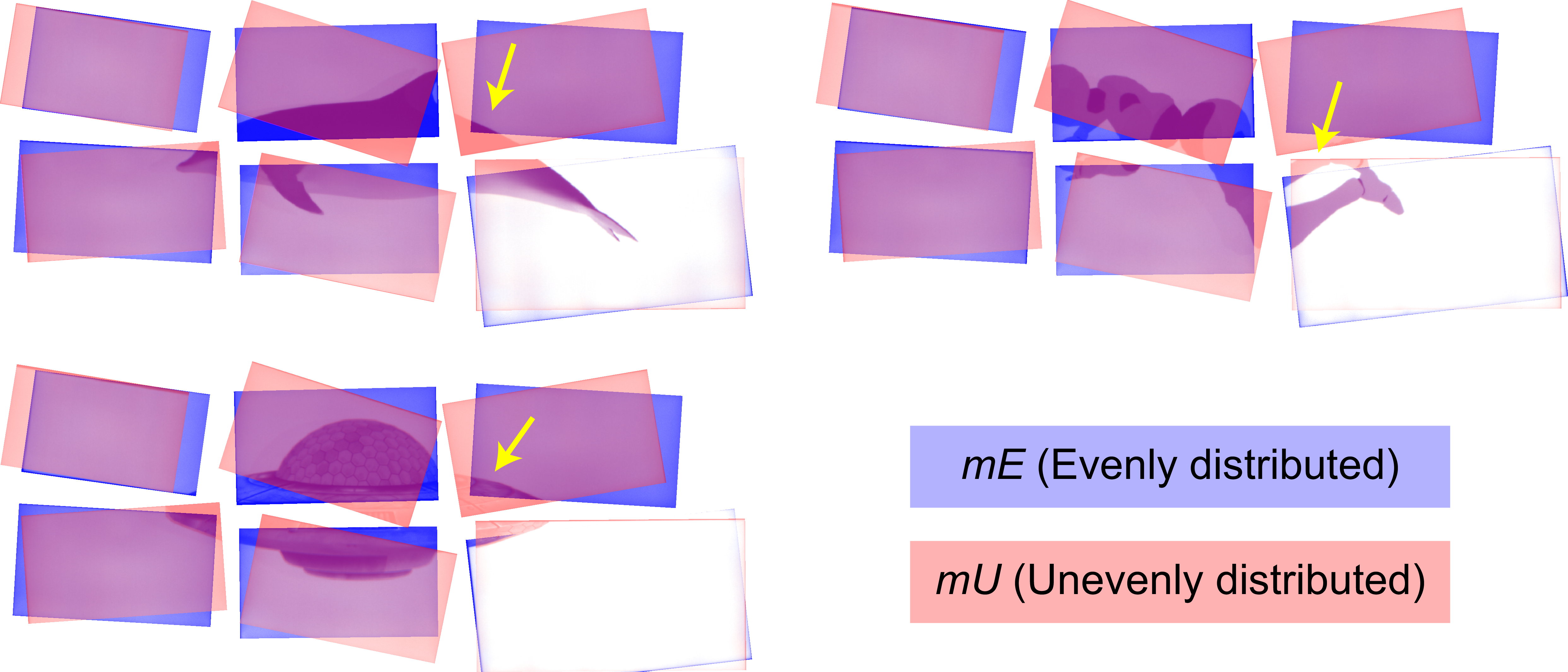}
    \caption{The comparison between \textit{mE} (evenly distributed monitors) and \textit{mU} (unevenly distributed ones) for each 3D target. The yellow arrows indicate the target area that is observed more in \textit{mU} than in \textit{mE}.}
    \label{fig:monitor-comp}
\end{figure}

Although the average gap widths between monitors were nearly identical, this measure included all gaps between the monitors' edges; the gap width specifically in the areas traversed by the 3D targets may have differed. Fig. \ref{fig:monitor-comp} shows an overlay of \textit{mE} and \textit{mU} from the viewpoint of the left-eye camera (via red filter), illustrating the 3D target positions. Overall, the visible target areas appear nearly equivalent between the two alignments. However, for all targets, the right portions of the objects are more visible in \textit{mU} than in \textit{mE}, as indicated by the yellow arrows. This increased visibility may have positively influenced both the perceived protrusion and the completion of the 3D images across multiple monitors.

\subsubsection{Animation}\label{sec:discuss-animation}

Animation had a significant effect on both P and C, with animated stimuli outperforming static ones, apparent from Fig. \ref{fig:FilterTest}(e). 
This result suggests that adding animation to the presented 3D images is desirable when possible. This improvement can be attributed to multiple factors. Animation introduces kinetic depth cues from changes in object orientation. More broadly, it allows the visual system to integrate shape and depth cues across multiple frames over time. This temporal integration may help to build a more stable and complete 3D percept, which strengthens both the protrusion and completion effects. 

\subsection{Summary}

Based on our findings, we propose the following guidelines for enhancing the perceived protrusion and completion of 3D images on BrickDisplay:

\begin{enumerate}[label=\alph*)]
\item Specialized local processing (e.g., local scaling; LS) was unnecessary in our study: the original texture with appropriate background selection (OW) often achieved high protrusion and completion when PT was approximately satisfied. The OB condition (a black background) consistently scored lowest due to PT violation at boundaries (bezel-induced). Textureless targets (B or G) often yielded high protrusion and completion, possibly because the information to be perceptually completed across gaps is simpler than for textured targets.
\item Under our predominantly white-background stimuli, darker gaps (\textit{gB}) were advantageous because they tended to satisfy PT while preserving high contrast between the target and background.
\item Target geometry matters: thicker objects with simpler contours (Dolphin, UFO) scored higher, whereas thin objects with complex contours (Swimmer) seemed more susceptible to disruption by the physical gaps, weakening completion.
\item The gap width between monitors does not need to be uniform. Instead, the amount of target content falling within the gaps may be more relevant to protrusion and completion than the average gap width alone, highlighting the importance of preserving sufficient visible target regions across monitors.
\item Animation was beneficial, providing kinetic depth cues and enabling temporal integration of shape and depth cues across frames, which strengthened both protruding and completion.
\end{enumerate}

\section{Evaluation on Mixed Reality object presence}\label{sec:Presence}



Unlike conventional displays that confine imagery to a screen, BrickDisplay leverages fragmented visual information across separated monitors to create the compelling illusion of a single, coherent 3D object that spans the physical gaps between them. This makes the virtual object appear to coexist with the viewer in their physical space, and therefore evaluating the resulting MR presence is a central goal of our study. To address this, we turn to the concept of mixed reality (MR) presence, which quantifies the feeling that a virtual object truly exists in the real world \cite{MR-presence-survey}.


Presence—the subjective sensation of "being there"—is a cornerstone metric for evaluating immersive technologies like virtual reality (VR) \cite{slater1997framework,witmer1998-VRpresence,schuemie2001-VRpresence}, and MR \cite{MR-presence-survey}. 
Evaluating MR presence, however, presents a significant methodological challenge. Despite extensive research \cite{toet2021hpq,gandolfi2025arps,mikropoulos2026parq}, there is no universally accepted standard for its measurement \cite{MR-presence-survey}. Many studies repurpose questionnaires from VR, which has different conceptual foundations, or rely on custom-made instruments that lack rigorous validation. One of the most promising frameworks designed to overcome these issues is the Mixed Reality Experience Questionnaire (MREQ) \cite{MREQ}. While the MREQ is still pending full experimental validation \cite{regenbrecht2019preaching,xu2023user,xu2024enhancing}, it offers the most systematic and comprehensive approach available for structuring the complex user, object, and environmental relationships in MR. Therefore, we adopt it as the most suitable instrument for our study.

Specifically, we focus on the object presence—the perceived existence of the 3D image itself—as it most directly captures the unique perceptual phenomenon produced by the BrickDisplay.

\subsection{Experimental Setup}
The experimental environment was based on the PT experiment described in Sec. \ref{sec:eval-PT}. In this experiment, only the BrickDisplay was used to present the stimuli, while the large monitor was used solely for presenting the questionnaires with a white background. The black gap texture (\textit{gB}) was used exclusively. 
Microsoft HoloLens 2 was used for the MR instruction, and Unity 6000.0.44f1 was employed for HoloLens 2 application development.


\subsection{Stimuli}

The target stimuli were the same as those used in Sec. \ref{sec:eval-PT}: 3D images of a Dolphin, Swimmer, and UFO. All targets included temporal changes in their appearance, consisting of either object animation alone or a combination of rigid-body motion and object animation. The Swimmer and UFO used the same temporal changes as in Sec. \ref{sec:eval-PT}. For the Dolphin, a 30$^\circ$/s rigid-body rotation around the \textit{Y}-axis was added to the original up-and-down animation of its head and tail. This additional rotation was introduced to increase frame-to-frame changes in the visible 3D shape and contours.
The image sizes on the BrickDisplay (width × height) were approximately 1.30 × 0.45 m (19.41 × 6.78$^\circ$ visual angle), 1.38 × 0.48 m (20.58 × 7.23$^\circ$), and 1.20 × 0.55 m (17.95 × 8.28$^\circ$), respectively. As stimuli were presented exclusively on the BrickDisplay in this experiment, the images were scaled to fit this area, making them larger than those used in Sec. \ref{sec:eval-PT-stimuli}.

\subsection{Condition}\label{sec:presence-condition}

The experiment followed a factorial design with three monitor alignments (gap widths), three target types, two background luminances, and two disparities. Three monitor alignments were introduced to investigate how the degree of object completion affects MR object presence. These were: small (S), medium (M), and large (L) gaps, as shown in Fig. \ref{fig:presence-proc}(a). The average gap widths were 
$29.80 \pm 12.08$ mm
($0.45 \pm 0.18^\circ$ visual angle), 
$63.92 \pm 8.66$ mm
($0.96 \pm 0.13^\circ$), 
and 
$103.05 \pm 8.28$ mm
($1.55 \pm 0.13^\circ$), respectively. 
The detailed gap-width measurement procedure and results are provided in Appendix \ref{sec:app-gap-width} (Figs. \ref{fig:gap-dist-calc} and \ref{fig:gap-dist-summary}), and the measured monitor geometries are shown in Appendix \ref{sec:app-monitor-pos} (Fig. \ref{fig:monitor-geometry}).
In the S condition, the monitors were arranged without any gaps, and the value of $0.449^\circ$ corresponds to the bezel width. The targets were displayed in two modes: Original with White background (OW) and Original with Black background (OB). The disparities for target presentation were 1$^\circ$ (protruding) and -0.5$^\circ$ (recessed).

\subsection{Procedure}\label{sec:presence-procedure}

\begin{figure}[t]
    \centering
    \includegraphics[width=\linewidth]{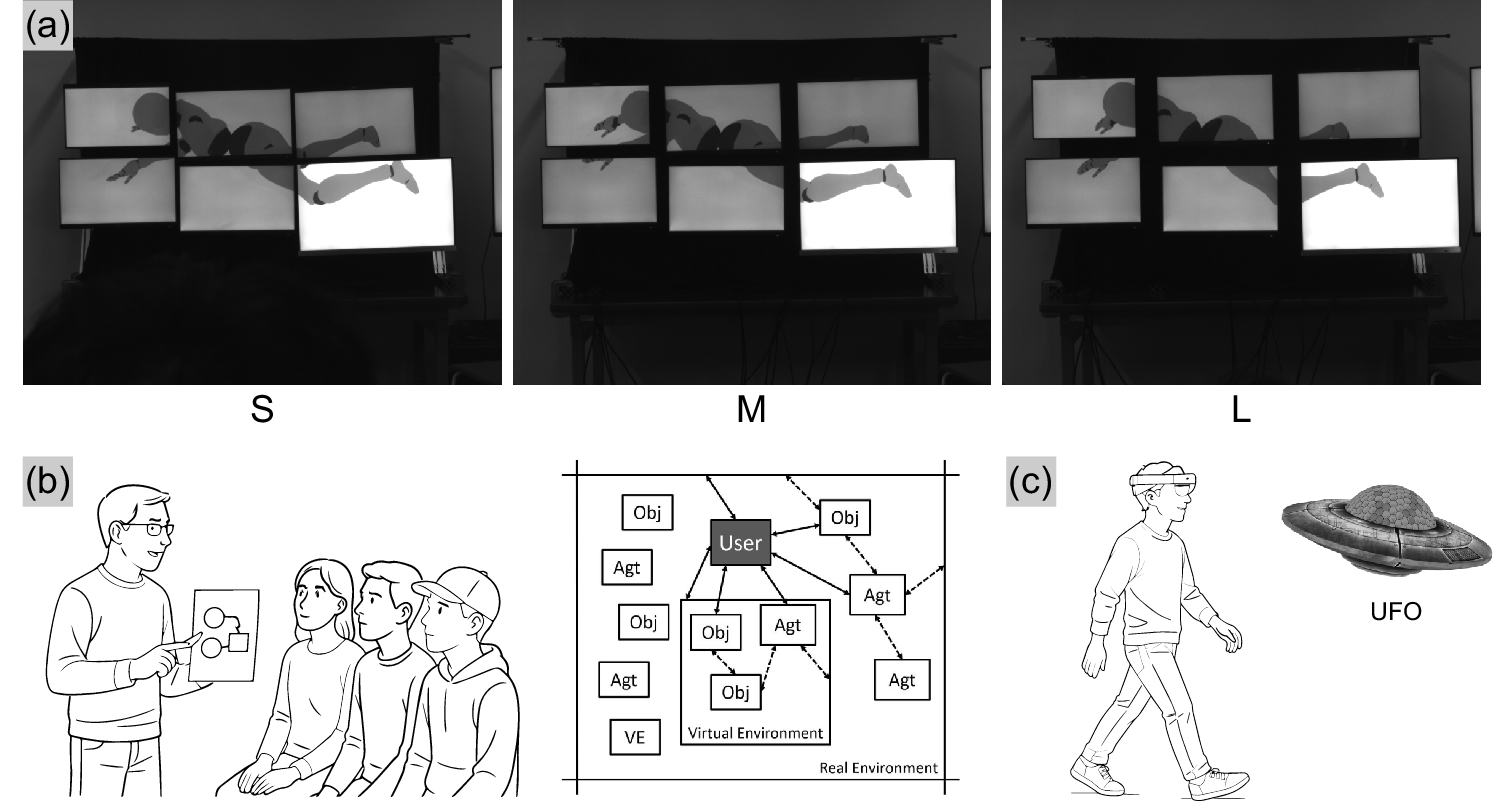}
    \caption{(a) Monitor arrangements used in the experiment, each corresponding to small (S), medium (M), and large (L) gap widths, respectively.
(b, c) Procedure for explaining MR presence to participants prior to the experiment (Sec. \ref{sec:presence-procedure}).
(b) The experimenter explains the concept using schematic diagrams of MR elements and their relationships \cite{MREQ}.
(c) Before the experiment, each participant wears a HoloLens 2 to view the 3D image, which is also presented on the BrickDisplay during the experiment. Participants occasionally walk toward the 3D object to experience their spatial location as "it is there." Through this process, they become familiar with the sense of MR object presence.}
    \label{fig:presence-proc}
\end{figure}

The participants were the same as in Sec. \ref{sec:eval-PT}. 
As in Sec. \ref{sec:PT-procedure}, up to three participants took part in the experiment simultaneously, seated side by side with keyboards placed on their knees.

The MR concept was explained to participants prior to the experiment, as illustrated in Fig. \ref{fig:presence-proc} (b, c). The experimenter first presented example photographs depicting people experiencing MR through optical see-through displays, along with an overview diagram illustrating the relationships between the user and MR elements \cite{MREQ} (Fig. \ref{fig:presence-proc}(b)). To allow participants to experience MR object presence, they were then instructed to wear a Microsoft HoloLens 2 and observe floating 3D images—identical to those used in the experiment (Dolphin, Swimmer, and UFO)—as shown in Fig. \ref{fig:presence-proc}(c). These 3D images were positioned approximately 2 m from the participants, corresponding to the viewing distance for 1$^\circ$ disparity in the BrickDisplay. Participants viewed each target for 10 seconds and were instructed to walk toward it, encouraging them to perceive the 3D image as being located at a fixed position in real space. This procedure familiarized participants with the concept of MR object presence.

Prior to the main experiment, a practice session was conducted using the monitor alignment of the first experimental session. The practice session included 3 (targets) $\times$ 2 (scaling modes) $\times$ 2 (disparities) = 12 trials, and was performed once to familiarize participants with the task.

The main experiment consisted of 72 trials per participant ($3 \text{ monitor alignments} \times 3 \text{ targets} \times 2 \text{ scaling modes} \times 2 \text{ disparities} \times 2 \text{ blocks}$). These trials were organized into three sessions, each corresponding to one monitor alignment, with 24 trials per session. Monitor alignments were changed between sessions. For each participant group of up to three participants, the order of conditions within each session was randomly shuffled, and the order of sessions, corresponding to the order of monitor alignments, was also randomized.

Each experimental trial proceeded as follows. An animated 3D image was presented on the BrickDisplay for 15 seconds while participants wore anaglyph 3D glasses. Subsequently, three MR presence questions were presented sequentially on the adjacent large monitor. Participants responded to each question using a five-point Likert scale (1–5) via keyboard, following the same answering procedure described in Sec. \ref{sec:PT-procedure} (the response distribution in Fig. \ref{fig:answer-distribution}(b) in the Appendix suggests that participants used the scale meaningfully.) For the five-point Likert scale, 5 indicated “strongly agree,” 3 indicated “neither agree nor disagree,” and 1 indicated “strongly disagree." Participants were instructed beforehand to make these agreement ratings with reference to their experience with HoloLens 2, using that experience as the benchmark for the maximum rating of 5. Once all questions were answered, a two-second interval was inserted before the next trial began.

The three MR presence questions were derived from the Mixed Reality Experience Questionnaire (MREQ) \cite{MREQ}:
\begin{description}
\item[Q1] \textbf{[VO–RE $\neq$ VE]} Was the presented 3D image perceived to exist in the real world rather than in the virtual world?
\item[Q2] \textbf{[P(VO)]} Did you perceive that the 3D image was located there (i.e., did it exist in that place)?
\item[Q3] \textbf{[Usr–VO]} Did you feel that the presented 3D image was located in the same space where you were? (i.e., did you feel you could walk to reach it?)
\end{description}
The questionnaire items were translated into the participants’ common native language.

\subsection{Results}\label{sec:presence-result}

\begin{figure}[t]
    \centering
    \includegraphics[width=\linewidth]{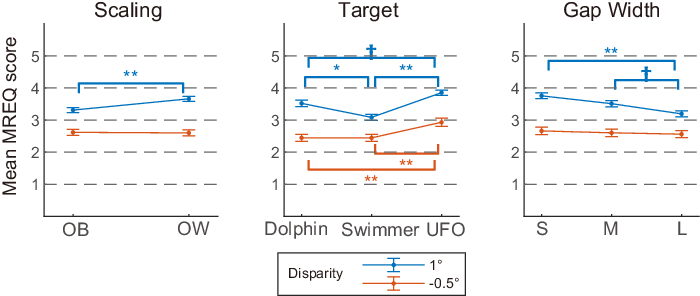}
    \caption{Experimental results showing the averaged scores of the three MREQ questions for different scaling modes, target types, and monitor gap widths (Sec. \ref{sec:presence-result}). The error bar indicates a standard error (1SE). Significance levels of \textit{p} are indicated as ** for $p < 0.001$, * for $p < 0.01$, and $^{\dagger}$ for $p < 0.05$.}
    \label{fig:res-Presence}
\end{figure}
\begin{table}[t]
    \centering
    \caption{Experimental results for MR object presence induced in the BrickDisplay (Sec. \ref{sec:Presence}). Significance levels of \textit{p} are indicated as ** for $p < 0.001$, * for $p < 0.01$, and $^{\dagger}$ for $p < 0.05$. $df_1$ denotes the numerator degrees of freedom. The denominator degrees of freedom ($df_2$) were 630 for all $F$ tests.}
    \begin{tabular}{lcccc}
        Condition & $df_1$ & \textit{F}($df_1$,630) & \textit{p} & $\eta^2_p$ \\ \cmidrule(lr){1-1} \cmidrule(lr){2-5} 
        
Target & 2 & 29.6 & \textbf{$<$0.001**} & 0.086 \\  
Gap Width & 2 & 9.1 & \textbf{$<$0.001**} & 0.028 \\  
Disparity & 1 & 164.9 & \textbf{$<$0.001**} & 0.207 \\  
Scaling & 1 & 6.8 & \textbf{0.010*} & 0.011 \\ \cmidrule(lr){1-1} \cmidrule(lr){2-5}
Target × Gap Width & 4 & 0.6 & 0.636 & 0.004 \\  
Target × Disparity & 2 & 3.7 & \textbf{0.026$^\dagger$} & 0.012 \\  
Gap Width × Disparity & 2 & 4.8 & \textbf{0.009*} & 0.015 \\  
Target × Scaling & 2 & 1.5 & 0.216 & 0.005 \\  
Gap Width × Scaling & 2 & 0.2 & 0.832 & 0.001 \\  
Disparity × Scaling & 1 & 8.2 & \textbf{0.004*} & 0.013 

    \end{tabular}
    \label{tbl:Presence}
\end{table}

\subsubsection{Reliability and validity of the questionnaires}
First, the reliability and validity of the three questionnaires were examined to determine whether they measured a single underlying construct of object presence in MR.
Because the questionnaire comprised only three conceptually homogeneous items, adopted verbatim from an existing instrument \cite{MREQ}, internal‐consistency reliability was considered the most appropriate check at this stage. Cronbach’s alpha provides a direct estimate of shared variance among items and, for very short scales, offers evidence of unidimensionality comparable to more data‐hungry factor-analytic indices such as KMO or Bartlett’s test, whose sampling requirements (e.g., $>$ 50 observations and $\geq$ 4 variables) are not met here \cite{cronbach1951coefficient,bonett2002sample}. Accordingly, we report $\alpha$ values above 0.70 and corrected item–total correlations exceeding 0.30, which are widely regarded as sufficient justification for averaging items into a composite score when further dimensional analyses are impracticable \cite{clark2016constructing}.

Cronbach’s alpha for our data was 0.965, and corrected item-total correlations were 0.945, 0.926, and 0.938 for Q1, Q2, Q3, respectively, all of which exceeded the reliability threshold. Therefore, the average of Q1–Q3 was used in subsequent analyses.

\subsubsection{Analysis on the scores}

Fig. \ref{fig:res-Presence} shows the mean and standard error of the scores across the three questionnaires for varying background luminances, targets, disparities, and gap widths. We conducted a four-way ANOVA, with participant as a random factor, on the averaged questionnaire responses after applying ART \cite{ART}, as the normality assumption was violated (Kolmogorov–Smirnov test \cite{kolmogorov-smirnov-test}, $p < 0.05$).

Results are summarized in Table \ref{tbl:Presence}. Significant main effects were found for target, gap width, and disparity ($p < 0.001$), and for scaling ($p = 0.010$), along with several significant interactions. 

The $\eta^2_p$ values in Table \ref{tbl:Presence} show that disparity had the largest effect on MR object presence (0.207), followed by target type (0.086). Gap width and scaling had smaller main effects (0.028 and 0.011), and all interaction effects were limited in magnitude ($\leq$0.015). Thus, MR object presence was primarily determined by protruding disparity, while target geometry provided a secondary contribution and gap width and PT-supporting background selection further modulated presence, particularly when the target protruded.

\subsubsection{Post-hoc test}

To further examine these interactions, we conducted a post-hoc multiple comparison test using ART-C \cite{ART-C} with Bonferroni correction within each disparity condition.


For scaling, OW significantly outperformed OB with 1$^\circ$ disparity ($t$(630) = –3.937, $p < 0.001$), while no significant difference was observed with -0.5$^\circ$ disparity. This highlights the crucial role of PT in enhancing perceived MR object presence when the target protrudes, but not when it is recessed.

For targets with 1$^\circ$ disparity, scores followed the order UFO $>$ Dolphin $>$ Swimmer, with significant differences across all pairwise comparisons ($p \le 0.029$). With -0.5$^\circ$ disparity, UFO significantly outperformed both Dolphin and Swimmer ($p < 0.001$). These results are consistent with a tendency for thicker targets to elicit higher MR object presence scores, particularly when they protrude.

For gap width with 1$^\circ$ disparity, both small (S) and medium (M) widths produced significantly higher scores than large (L) width ($t$(630) = 5.228, $p < 0.001$ and $t$(630) = 2.955, $p = 0.048$, respectively), whereas S and M did not differ significantly ($t(630) = 2.273$, $p = 0.350$). This suggests that the effect may plateau when the gap width is at or below 0.96$^\circ$ (M condition). Conversely, when targets were recessed (-0.5$^\circ$ disparity), gap width had no significant effect, suggesting that its influence on MR object presence is primarily relevant when the object protrudes.





Taken together, these findings suggest that PT establishment, narrower gap widths ($\leq 0.96^\circ$), and larger target geometry synergistically contribute to higher MR presence scores when the target protrudes (1$^\circ$ disparity). Larger objects appear to support stronger protrusion and completion effects, thereby enhancing the perception of real-world presence in the BrickDisplay. %
In the OW condition with 1$^\circ$ disparity—where the 3D image was designed to protrude from the monitors and PT was theoretically established—the MREQ score was notably high ($3.663 \pm 0.078$, mean $\pm$ standard error). In contrast, the OB condition with 1$^\circ$ disparity, in which the image also protruded but PT was not established, yielded a lower score ($3.312 \pm 0.075$). 

For recessed targets ($-0.5^\circ$ disparity), a significant enhancement in presence was observed only for the large target (UFO).

\subsection{Conclusion}
In conclusion, BrickDisplay can evoke a strong sense of MR object presence, particularly under favorable conditions involving thicker targets, protruding disparity, PT establishment, and smaller gap widths. Under such conditions, BrickDisplay can create a compelling feeling of “being there” and perceiving the virtual object as physically existing in the real world, reminiscent of the experience provided by optical see-through displays such as the HoloLens 2, while requiring only lightweight 3D glasses.

\section{Demonstration}\label{sec:demo}

\begin{figure}
    \centering
    \includegraphics[width=\linewidth]{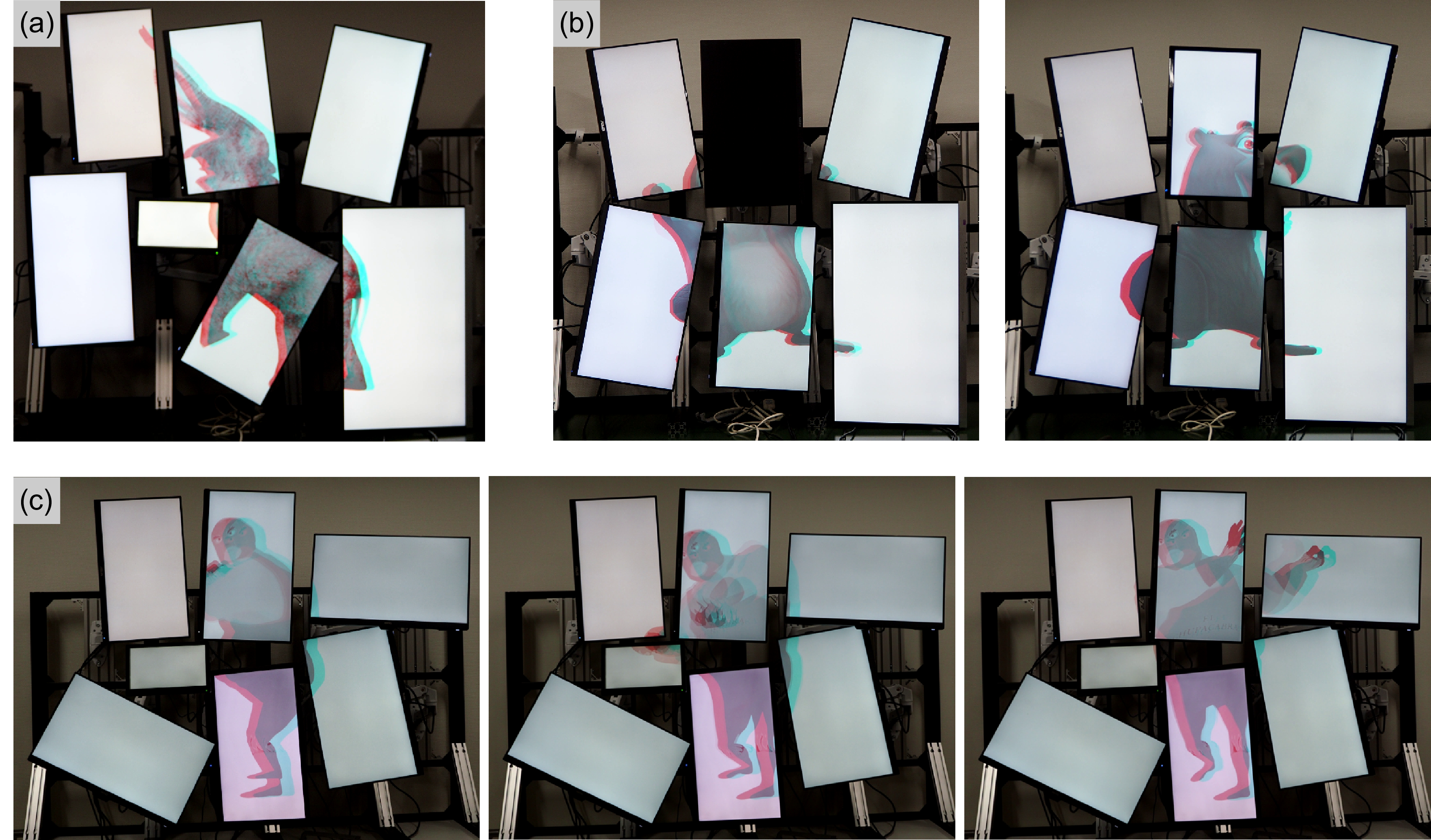}
    \caption{Demonstration photographs of BrickDisplay.
(a) By rotating and adjusting the position of the monitors, BrickDisplay can accommodate tall images, enabling life-size display of large objects such as elephants. Various monitor types can be combined, including the integration of smaller monitors.
(b) Because the system is not limited to a specific monitor type, any malfunctioning monitor can be quickly replaced with another, allowing for rapid repairs.
(c) Demonstration of life-size batting movements displayed in 3D. This capability can be applied to sports visualization, enabling detailed observation and feedback on athletic performance.}
    \label{fig:demo}
\end{figure}

This section showcases several potential applications of the BrickDisplay. As illustrated in Fig. \ref{fig:demo}(a), the monitors can be oriented vertically to present tall targets, while a horizontal layout remains available for wide targets. By arranging the monitors with moderately large gaps—within the range that preserves object presence as demonstrated in Sec. \ref{sec:Presence}—the presentation area can be expanded, enabling life-size display of large animals, humans, or characters.

Because BrickDisplay is compatible with any type of monitor, a malfunctioning unit can be quickly replaced with a different model, as shown in Fig. \ref{fig:demo}(b).
Furthermore, as illustrated in Fig. \ref{fig:demo}(c), the system is well-suited for displaying life-size 3D forms of athletes. Owing to its modularity and ease of repair, BrickDisplay can be installed in proximity to potentially hazardous locations, such as batting cages or poolside areas. In such scenarios, athletes can review their form in life-size 3D using only lightweight 3D glasses, making it a practical and valuable tool for performance feedback.

\section{Discussion}\label{sec:discussion}

\subsection{Anaglyph crosstalk and grayscale limitation}
The anaglyph method used in BrickDisplay inherently suffers from crosstalk that cannot be fully suppressed, as introduced in Sec. \ref{sec:anaglyph-filters}. While this method typically entails grayscale imagery, color anaglyph techniques could also be employed. Luminance imbalances between the left and right eyes are also unavoidable, which may reduce stereoscopic depth perception \cite{pulfrich-effect,kooi2010real}. 
Thus, the scores reported in Secs. \ref{sec:eval-PT} and \ref{sec:Presence} may have been attenuated by residual anaglyph crosstalk, especially through the red filter, and by between-eye luminance imbalance. Nevertheless, we believe this limitation remains acceptable given the primary design objective—deployment with readily available, general-purpose monitors.

\subsection{Inter-monitor color-gamut mismatch}
Achieving perfect color-gamut matching between monitors from different manufacturers remains challenging, even with commercial calibration tools. As noted in Sec. \ref{sec:monitors} and Appendix \ref{sec:app-monitor-lum-crosstalk}, post-calibration maximum luminance values differed with a standard deviation of 73.6 cd/m$^2$. These luminance differences may have affected perceived image uniformity, observers' luminance adaptation, and absolute rating levels; therefore, while our condition-wise comparisons remain valid because the same monitor configuration was used across all conditions, the absolute scores should be interpreted within the tested display configuration. 
Future work could explore advanced color calibration techniques from multi-projector systems to mitigate this issue~\cite{pjanic2018seamless}. However, the physical gaps between displays in BrickDisplay may relax the stringent need for the seamless color uniformity required in traditional tiled or multi-projector setups.

\subsection{Gap Width Optimization}

Although optimal gap width is a frequent concern in display design, the current study provides only partial guidance. 
In our object presence study (Sec. \ref{sec:Presence}), no significant difference was observed between the two smaller gap widths (0.45$^\circ$ and 0.96$^\circ$). However, the limited number of tested levels does not allow us to determine a precise threshold or establish whether the effect truly plateaus within this range.
While this suggests diminishing returns below a certain threshold, the finding stems from cognitive-effect measures and warrants further psychophysical validation across a wider range of gap widths.


\subsection{Monitor bezel effects}

The black monitor bezels may have influenced the perceived lightness of the gaps and may have attenuated or interacted with the effect of the gap texture. In the white-background conditions (i.e., all conditions other than OB), the gaps were partially dark because of the black bezels, which could theoretically facilitate PT. By contrast, in the black-background condition (OB), the presence of black bezels may have attenuated the induction of PT. 
This interpretation is in line with the low scores observed for the OB condition across the gap-texture conditions. Therefore, for BrickDisplay systems built from standard monitors with black bezels, black image-background conditions such as OB may be less suitable for inducing PT. At the same time, because this study was application-oriented, we used standard monitors with bezels consistently under all conditions to reflect practical use. Thus, the independent contribution of bezel luminance cannot be directly quantified from the present experiment. The results should therefore be interpreted as the effects of gap texture under a fixed-bezel configuration.

\section{Conclusion and future works}\label{sec:conclusion}

This study introduced BrickDisplay, a multi-monitor system capable of presenting 3D images that extend beyond bezels and gaps, even across heterogeneous displays. Through systematic experiments, we examined how target type, image-intensity scaling, gap texture, monitor alignment, and animation influence protrusion and completion effects, leading to practical design guidelines for delivering high-quality protruding 3D imagery to the general public.

We further demonstrated that, under favorable conditions, BrickDisplay can evoke a strong sense of mixed reality (MR) object presence—evaluated with reference to the Microsoft HoloLens 2 experience—using only lightweight anaglyph 3D glasses, highlighting its accessibility and practicality. Future work should investigate the minimum gap width needed to maintain visual quality and explore non-coplanar or irregular monitor arrangements, which could broaden the system’s applicability in real-world settings.

\section*{Acknowledgments}
This work was supported by JST, ACT-X Grant Number JPMJAX21KH.